\documentclass[letterpaper]{article} 
\usepackage{aaai25}  
\usepackage{times}  
\usepackage{helvet}  
\usepackage{courier}  
\usepackage[hyphens]{url}  
\usepackage{graphicx} 
\usepackage{natbib}  
\usepackage{caption} 
\usepackage{algorithm}
\usepackage{algorithmic}
\usepackage{listings}
\DeclareCaptionStyle{ruled}{labelfont=normalfont,labelsep=colon,strut=off} 
\title{AAAI Press Formatting Instructions \\for Authors Using \LaTeX{} --- A Guide}
\usepackage{bibentry}

\usepackage{comment}
    
\usepackage[dvipsnames]{xcolor}

\usepackage{url}
\usepackage{amsmath}
\usepackage{fancybox}
\usepackage{tcolorbox}

\usepackage{amsmath}
\usepackage{latexsym}
\usepackage[capitalize]{cleveref}
\usepackage{microtype}
\usepackage[T1]{fontenc}
\usepackage[utf8]{inputenc}
\usepackage{tabularx}
\usepackage{booktabs}
\usepackage{multirow}
\usepackage{xspace}
\usepackage{enumitem}
\setlist[enumerate]{itemsep=0mm}
\usepackage{fontawesome} 
\usepackage{amssymb}
\usepackage{pifont}

\makeatletter
\g@addto@macro\@floatboxreset\centering
\makeatother

\usepackage{xspace}
\graphicspath{{Figures/}}

\makeatletter
\DeclareRobustCommand\onedot{\futurelet\@let@token\@onedot}
\def\@onedot{\ifx\@let@token.\else.\null\fi\xspace}

\makeatother

\setkeys{Gin}{width=\textwidth}
\title{How AI Can Be Used To Contribute To \\
Poverty Alleviation Without Deepening Inequality}
\author{
    Angana Borah\textsuperscript{\rm 1},
    Zara Burzo\textsuperscript{\rm 2},
    Ron Eglash\textsuperscript{\rm 3},
    Mahzad Khoshlessan,\textsuperscript{\rm 1}\\
    Zhijing Jin\textsuperscript{\rm 4,5},
    Ramaswami Mahalingam\textsuperscript{\rm 1},
    Joan Nwatu\textsuperscript{\rm 1},
    Minal R. Patel\textsuperscript{\rm 1},\\
    Álvaro Vega-Hidalgo\textsuperscript{\rm 1},
    Tiffany Wu\textsuperscript{\rm 1},
    Laura Lein\textsuperscript{\rm 1,\textdagger},
    Rada Mihalcea\textsuperscript{\rm 1,\textdagger}
}

\affiliations{
    \textsuperscript{\rm 1}University of Michigan, USA\\
    \textsuperscript{\rm 2}Skyline High School, USA\\
    \textsuperscript{\rm 3}Center for Generative Justice, USA\\
    \textsuperscript{\rm 4}EuroSafeAI, Switzerland\\
    \textsuperscript{\rm 5}University of Toronto, Canada\\[0.4em]
}

\begin{document}

\nocopyright
\maketitle

\begingroup
\renewcommand{\thefootnote}{}
\footnotetext{%
    \textsuperscript{\textdagger}Co-senior authors.
    \par
    \textit{Accepted at the International Association for Safe
    and Ethical AI Conference (IASEAI 2027).}
}
\endgroup

\begin{abstract}
Poverty is consistently identified as one of the world’s most pressing challenges. Although recent years have brought significant advances in AI with impact across many disciplines, we still have limited understanding of how AI can help address poverty and conversely, how it may amplify existing or create new inequalities. In this paper, we examine where AI may complement and contribute to addressing core barriers faced by individuals and communities living in poverty, including limited basic resources, unequal access to healthcare and education, limited mobility and infrastructure, and structural imbalances in representation and power. We also identify key risks associated with the use of AI, such as widening socio-economic gaps, reinforcing systemic biases, and accelerating job displacement, and suggest strategies to mitigate these harms. Finally, we outline research opportunities that connect the above domains through shared goals of community participation, accessible design, accountability and greater agency for low-income communities. Our aim is to chart a path for AI innovation that contributes meaningfully to poverty alleviation without reinforcing existing inequalities or introducing new disadvantages.
\end{abstract}

\section*{Introduction}

Poverty remains a major global challenge: nearly 700 million people (about 8.5\% of the world’s population) live in extreme poverty, surviving on less than \$2.15 per day and an additional 3.5 billion people (44\% of the global population) live in poverty on less than \$6.85 per day. There has been little improvement since the 1990s due to population growth~\cite{worldbank2024poverty}. Poverty also extends beyond income: limited access to food, education, healthcare, stable housing and economic opportunities can reinforce one another and make it difficult to improve circumstances.  

Although these issues are global, this paper focuses on the U.S., which, despite being a high-income country, has one of the highest poverty rates among OECD nations, second only to Costa Rica as of 2022~\cite{canning2026poverty}. Furthermore, the degree of economic inequality (the contrast between the highest and lowest earners) in the U.S. has grown substantially over the previous five decades. The Gini coefficient (a measure of economic inequality commonly used for international comparisons) in the U.S. was 39.8 in 2021, putting it alongside Peru, Micronesia, and Morocco~\cite{worldpopulationreview2025gini}. Finally, a substantial fraction of U.S. residents is living on less than two dollars a day and is often unable or unwilling to access support services and get income from irregular short-term jobs~\cite{edin20152}. Thus, it repeats and deepens the cycle of medical/education debt,  overdue rent, and other needs that leave impoverished families deeply underwater financially~\cite{gillespie2025bankrate}.

\begin{figure}[!t]
\centering
\includegraphics[width=\linewidth]{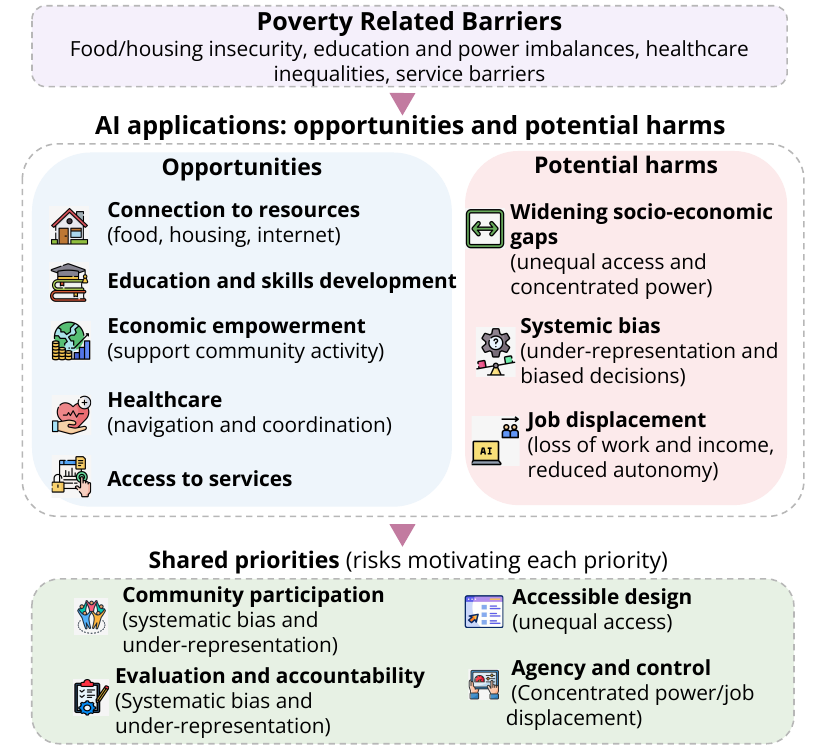}
\caption{AI opportunities, potential harms, and directions for research priorities for addressing poverty-related barriers.}
\vspace{-10.5pt}
\label{fig:ai_poverty_main}
\end{figure}

AI has been increasingly proposed as a way to address some of these barriers~\cite{vinuesa2020role}. AI systems may help identify needs and barriers such as food and housing insecurity, connect people with services, support education and healthcare or improve allocation of public resources. They can span different levels of action: assisting an individual seeking support~\cite{baillifard2025effective} or helping institutions plan and deliver services~\cite{kube2019allocating}. 
Poverty is fundamentally a structural and socioeconomic challenge, and AI cannot substitute for investments in housing, healthcare, education and so on. Therefore, its potential contribution could be considered alongside existing interventions, including recognizing circumstances in which non-AI approaches may be more effective. At the same time, AI systems can also deepen and introduce new inequalities~\cite{obermeyer2019dissecting}, such as widening economic gaps, reinforcing existing biases, and replacing jobs that disproportionately affect low-income groups. Furthermore, it can also change the conditions of work and concentrate the benefits of innovation among a select few stakeholders with resources and power~\cite{korinek2025concentrating}. 
To navigate this potential dual use of AI, in this paper we ask: \textbf{How can AI complement existing efforts and contribute to address poverty-related barriers without amplifying existing inequalities or creating new forms of disadvantages for low-income communities?} 

To address this question, we outline a path toward grounding AI in the needs and lived experiences of low-income communities (Fig~\ref{fig:ai_poverty_main}). AI's contribution to poverty alleviation depends not only on technical performance, but also on accessible benefits, responsiveness to people's needs and constraints and community agency. Guided by these perspectives, and focusing primarily  on the United States (with selected examples from low- and middle-income countries for additional perspectives), this paper makes three contributions: (1) We synthesize opportunities for AI across five domains related to poverty: material resources, education and skills, economic empowerment, healthcare and access to services. (2) We assess risks that can undermine these opportunities: widening economic gaps, systemic bias and job displacement. (3) We outline research directions for developing and evaluating AI applications with low-income communities, increasing accessibility, participation, agency and accountability. These contributions can help researchers, policymakers, and practitioners identify where AI may help and what safeguards are needed. Throughout the paper, we differentiate between predictive and decision-support AI such as risk prediction models and resource allocation from GenAI (Generative AI) such as language models for tutoring and information navigation, as their capabilities and risks differ.


\noindent \textbf{About the paper.} The paper grew out of a large collaborative effort bringing researchers in poverty studies, AI, social work, psychology, education and public health. Through a workshop and multiple brainstorming conversations, we investigated poverty-related challenges and the opportunities and limitations of AI in addressing them. This combination of domain knowledge and technical expertise is grounded by the constraints faced by low-income communities. Drawing on existing poverty research and interdisciplinary discussions, we identified recurring barriers experienced by low-income communities. These domains are intended to capture broad, interconnected challenges rather than an exhaustive or mutually exclusive taxonomy of poverty. In the paper, we first discuss poverty-related barriers and potential AI opportunities (Section~\ref{sec:poverty_sol}), then investigate AI-induced harms related to poverty (Section~\ref{sec:ai_poverty}), and connect these opportunities and risks to shared research priorities (Section~\ref{sec:ai_priorities}).

\section{Poverty-Related Barriers and Potential Role of AI}
\label{sec:poverty_sol}

Poverty encompasses many dimensions that go beyond a lack of income, and involve systemic barriers that limit access to essential resources, services, and opportunities. Addressing poverty requires a deep understanding of the complex factors that shape the lived experiences of individuals and communities, including food and housing insecurity, limited access to quality education, structural power imbalances, inequities in healthcare, and inadequate infrastructure. 
In this section, we discuss across five domains: (1) barriers experienced by low-income communities, (2) opportunities for AI to complement existing approaches and (3) conditions and risks that may limit its effectiveness or introduce additional harms. The illustrative scenarios (Figures 2-6) contextualize these barriers in everyday situations and motivate the discussion of potential interventions.

\subsection{\includegraphics[width=0.045\textwidth]{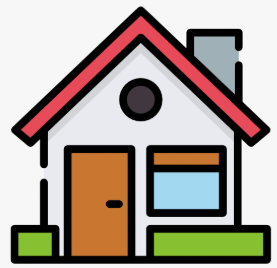} Limited Resources}

\noindent \textbf{Barriers.} Families in poverty are more likely to experience material hardship, including food shortage, contaminated water, and unhealthy habitation. Shortages in these areas are not only related to poverty, but in turn make it difficult to escape poverty. Impoverished families are more likely to live in neighborhoods with poor housing stock, irregular utilities, few outlets for purchasing healthy food, and relatively underfunded community services. Unreliable electricity, limited internet connectivity, and device and service costs can restrict opportunities for people. Deeply impoverished communities have worse health profiles and, in rural areas specifically, there is limited access to health care facilities, few opportunities for community-based employment, and low-quality housing.
Lack of food, clean water, electricity and safe housing make it difficult to escape poverty, raise healthy children, and stabilize family life. Families felt the ill effects even before COVID-19~\cite{iceland2021poverty}, which are particularly pronounced for children~\cite{rodems2020many}. The years of COVID highlighted the difficulties of families and communities to sustain children’s well-being when pressures on our society increase~\cite{cooney2022material}.

\begin{figure}[h]
\vskip -0.1in
\begin{tcolorbox}[width=.95\linewidth, colframe=black, colback=orange!10, boxsep=0mm, boxrule=1.5pt, arc=3mm]
\it \small
Maya works irregular shifts and is behind on rent after an unexpected expense. She may qualify for emergency assistance, but finding the right program, gathering documents, and visiting the office during work hours mean losing wages. She needs support before the rent deadline, yet obtaining it creates additional demands on her limited time and resources.
\end{tcolorbox}
\vskip -0.1in
\caption{\small Limited income, time, and administrative barriers can make emergency housing support difficult to obtain.}
\vskip -0.1in
\label{fig:vignette_resources}
\end{figure}

\noindent \textbf{Opportunities.} Maya's situation (Fig~\ref{fig:vignette_resources}) illustrates that finding assistance and obtaining it are two different problems; AI could help identify relevant programs/reduce application burdens as well as support institutions in allocating scarce resources. Therefore, these opportunities span two approaches: (1) Top-down approaches address local, federal and state government services. (2) Bottom-up approaches address worker-owned and cooperative network economic structures and investment in local communities.


Top-down approaches may complement existing public programs through predictive modeling, resource allocation, and personalized service delivery. For example, existing studies used counterfactual analysis to demonstrate how predictive models can reduce recurrent homelessness through improved allocation of existing services, while also identifying fairness trade-offs~\cite{kube2019allocating}. Similarly,~\citet{aiken2022machine} found that using ML to identify individuals in need of emergency cash assistance in Togo reduced the number of eligible individuals left without aid by 4–21\%, compared to selecting individuals based on where they lived. Furthermore, the effectiveness of these approaches depends on scale. In a study in Bangladesh,~\citet{aiken2025scalable} found that household surveys were more accurate in identifying families in poverty, while ML models were more cost-effective when identifying recipients for nationwide financial assistance programs. Mobile AI applications could also help identify nearby resources, such as emergency shelters and food assistance programs, provided that these applications accommodate limited connectivity~\cite{sezgin2025evaluating}. When integrated with the existing workforce (for example, social workers), these tools could support housing and welfare by reducing administrative burdens~\cite{rathore2024role}.

Bottom-up approaches can contribute to a community-based economy that repositions wealth generation at the grassroots, and actively prevent value extraction and exploitation~\cite{robinson2024computing, eglash2024computational, suresh2024participation}. These approaches are primarily driven by community ownership, collective action, and institutional arrangements rather than AI in itself. AI can play a complementary role through resource coordination, connecting local producers with consumers, and increasing the visibility of community assets that are overlooked by conventional economic systems~\cite{moser1998asset}. AI can also make community assets more accessible such that they can enter into circulation as worker-owned economic activity. Mechanisms by which this can occur include informal and artisanal activity~\cite{garvin2023counter}, platform cooperatives~\cite{bunders2022feasibility}, and community-based financial systems~\cite{robinson2025computing}. 

\noindent \textbf{Conditions and risks.} AI-based resource allocation may overlook households whose needs are poorly represented in administrative data. For example, optimizing aggregate outcomes may improve overall efficiency while leaving some households worse off. AI systems thus require clear allocation criteria, human review, and ways to contest decisions. Furthermore, improved allocation does not necessarily mean adequate resource supply. So, in some instances, expanding provision may be more effective than introducing AI-based allocation.

\subsection{\includegraphics[width=0.045\textwidth]{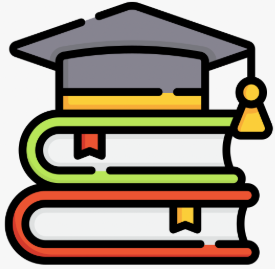} Education and Skill Development}

\noindent \textbf{Barriers.} Our society faces profound challenges in ensuring equitable access to education, particularly as technology reshapes learning and work. For example, consider a public school where students share outdated computers, while peers across town use individual tablets for personalized learning. Such resource disparities in under-resourced schools directly impact academic achievement and future opportunities~\cite{darling2010flat}. When a student is unable to access online research databases or complete digital assignments at home, they fall behind peers who have these tools readily available. These gaps extend beyond academics: many individuals lack crucial knowledge about their rights and available resources, leaving them unable to navigate systems effectively. Among other issues, they may miss scholarship opportunities due to unfamiliarity with application processes~\cite{gemreport2015education}.

Technology literacy also creates economic barriers. While some students learn coding and AI concepts in advanced computing labs at their high schools, others lack basic digital literacy. This has downstream implications in the workforce, as for instance a factory worker whose job now requires interfacing with AI-powered machinery may struggle without proper training. Currently, only 40\% of students worldwide receive technology literacy education~\cite{wef2020schools}. 

Alarmingly, younger individuals, who have traditionally been the primary participants in some form of education and schooling~\cite{ncesSEP2017archive}, are also the most affected by poverty. In the US alone, 17\% of children under age 18 live in poverty~\cite{jiang2016basic}, a rate that goes down to 11\% for ages 18 and higher. This issue gets further complicated when examining racial and ethnic differences, as a disproportionate number of non-White children live in poverty. Among children under 18 who live in poverty, 30\% are non-Latino White while the other 70\% consists of non-Latino Black, Latino, Asian, Native American, or from other racial groups~\cite{jiang2016basic}. Many of these children come from households where a language other than English (the primary language of the education system) is spoken. For example, 36\% of children in poverty are Latino, of whom the majority natively speak Spanish, creating additional barriers in education.

\begin{figure}[h]
\vskip -0.1in
\begin{tcolorbox}[width=.95\linewidth, colframe=black, colback=orange!10, boxsep=0mm, boxrule=1.5pt, arc=3mm]
\it \small Daniel struggles with mathematics, but his family cannot afford private tutoring. He shares a phone with his siblings and often has unreliable internet access, which makes digital assignments difficult to complete. When he ran into a difficult topic one day, he realized he had no one to turn to. Without that crucial guidance before the school day, he struggled to keep the pace and fell further behind.
\end{tcolorbox}
\vskip -0.1in
\caption{\small Unequal learning support, devices, and connectivity can compound educational disadvantage.}
\vskip -0.1in
\label{fig:vignette_education}
\end{figure}

\noindent \textbf{Opportunities.} Daniel's situation (Fig~\ref{fig:vignette_education}) highlights that affordable learning should remain usable with shared devices and unreliable connectivity. AI tools provide potential in addressing the above challenges, including creating greater access to educational resources and creating personalized learning experiences that meet the unique needs of students. For example, AI-based tools designed for limited connectivity could make learning support more accessible. For example,~\citet{pmlr-v273-hevia25a} propose an AI tool that combines a lightweight language model with retrieval from educational materials and is designed to operate offline with minimal computational resources.

Beyond learning support, digital technologies may help address barriers to higher education. For example, RaiseMe (https://www.raise.me/) enables students to earn micro-scholarships for achievements overlooked by traditional financial aid programs. While such initiatives do not necessarily require AI, generative AI could complement them by helping students identify relevant scholarships and navigate application requirements.



Moreover, traditional intelligent tutoring systems have been linked to improvements in educational outcomes~\cite{kulik2016effectiveness}. More recent work investigates the effectiveness of generative AI for personalized learning support~\cite{baillifard2025effective}. These systems have the potential to deliver one-on-one intensive tutoring that is accessible even to students and schools facing financial constraints~\cite{celepkolu2024unlocking}. Lastly, advanced machine learning algorithms can leverage large amounts of data to more accurately and identify students who are at risk of negative outcomes like chronic absenteeism and dropouts~\cite{lee2019machine, wu2024leveraging}. By enabling earlier interventions and supports, these tools can help address challenges before they escalate, thus improving students’ chances of academic success.

\noindent \textbf{Conditions and risks.} Many AI tutoring tools may also offer unequal benefits when students differ in access to devices, connectivity and teacher support (as discussed above). 
Furthermore, incorrect explanations, cognitive offloading, and over-reliance on generated answers can undermine independent learning~\cite{luckin2018machine, bastani2025generative}. These studies motivate evaluations beyond task performance, including sustained learning, motivation, and social interaction. Moreover, AI systems can misinterpret poverty-related constraints, such as unreliable internet access as student disengagement~\cite{michikyan2025differences}. These tools should thus support educators and be robustly evaluated for learning outcomes.


\subsection{\includegraphics[width=0.045\textwidth]{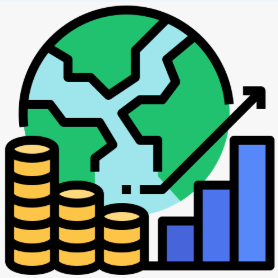} Power Imbalances and Economic Empowerment}

\noindent \textbf{Barriers.} The U.S. economy has developed in the context of weaker unions, fewer protections for wage workers, the growth of the ``gig economy'' and the declining share of the rewards of production going to workers. Since it is increasingly designed to extract as much labor, social, and ecological value as possible, while remitting a meager fraction of returns to labor, it is no surprise that poverty is the result. Moreover, the extraction process and the current planning process are self-reinforcing: the less money one has, the less political influence and economic leverage are available as a means of avoiding that exploitation. AI systems can exacerbate this systemic property by forcing lower-income communities out of previously available jobs, and by commodifying what were previously public services. 

For example, transportation decisions often disproportionately benefit specific communities while marginalizing others, as investments frequently favor affluent areas. Underserved groups, such as low-income individuals and minorities, may face inadequate public transit, restricted access to jobs, and environmental harms like increased pollution in their neighborhoods. These inequities perpetuate systemic inequalities, reinforcing existing injustices and limiting opportunities for disadvantaged communities~\cite{sanchez2003moving}. 

Such inequities can become embedded in the algorithms that increasingly control both the development of systems, and the conditions for labor across economic arenas. In some ways, AI-driven algorithms control platform-based workers' workflow and incentive structures (e.g., Amazon delivery, food delivery workers). Algorithms often restrict precarious workers’ agency instead of empowering them, contributing to further social marginalization and restricted social mobility~\cite{cameron2024making}. The conservative bias in AI algorithms prevents us from examining whether algorithms deliver social goods or accentuate poverty and inequalities~\cite{zajko2021conservative}. 


\begin{figure}[h]
\vskip -0.1in
\begin{tcolorbox}[width=.95\linewidth, colframe=black, colback=orange!10, boxsep=0mm, boxrule=1.5pt, arc=3mm]
\it \small Anima spends several days weaving a textile to sell online via a marketplace. After platform fees and delivery costs, very little remains from the sale. She wants to raise her prices, but worries that customers will choose cheaper, machine-made alternatives. Although selling elsewhere could help, building a new customer base takes time and money she cannot easily spare. This limits her control over her livelihood. 
\end{tcolorbox}
\vskip -0.1in
\caption{\small Dependence on platforms can limit workers' bargaining power and control over their livelihoods.}
\vskip -0.1in
\label{fig:vignette_platform}
\end{figure}
 
\noindent \textbf{Opportunities.} For artisans like Anima (Fig~\ref{fig:vignette_platform}), the value of AI depends on whether it improves their income and agency over their work. Applications that support design, marketing, and access to customers may be helpful, provided that workers retain the economic gains and greater control over their livelihoods. Therefore, it is important to include workers in how tools are developed and used. So, this requires considering how algorithms distribute power and benefits among workers, customers and platform owners. Shifting from algorithmic bias to algorithmic justice is a critical step in evaluating how algorithms affect various intersections of the supply chain, not just consumers or companies that own the platforms~\cite{kassam2022algorithmic}. While reducing algorithmic bias is essential, algorithms that are supposed to empower workers can also be appropriated to augment managerial control. So, it is critical to involve workers in the design and implementation process of algorithms~\cite{monod2024worker}. 

AI may complement existing efforts to address power imbalances in two ways. 
Public services provided by federal, state and local governments can be enhanced (by efficiency, data analysis, integration of multiple data sources, and so on) using AI. This however is dependent on the current political climate, and even when achieved, can be overturned in the next election. An alternative approach shifts AI ownership to the community, and embeds less extractive forms of economic activity, such as solidarity economies, community-based economies, and generative justice, into business ownership, horizontal value flows and other elements that avoid exploitation~\cite{robinson2024computing, eglash2024computational, suresh2024participation, arora2025creative}.

One advantage of the top-down government approach is that it makes large scale system planning more tractable. A public transportation system, for example, can be simulated by AI, accounting for more variables and scenarios than might normally be intractable for human researchers. It could also have its operations utilize real-time adjustments, resulting in better responses to emergencies, and more efficiency targeted in particular ways (e.g., when higher energy efficiency is needed, versus other priorities). Other large-scale systems in which AI might optimize planning, design, and data analysis to address poverty include sewage, water, energy, and health systems.

Bottom-up frameworks, in contrast, offer opportunities for less centralized approaches, but these can incorporate more decolonized elements, and long term “emergent strategies”~\cite{ritchie2023practicing} may be utilized to expand that to larger scales. For example, at the small scale, Robinson et al.~\cite{robinson2021authente} examined the problem of machine-made kente cloth fakes being sold as hand woven cloths in Ghana. They used a machine learning process to develop an application that can distinguish between hand-woven and authentic clothes, with the aim of reducing it to a cellphone size app in the near future. At larger scales, Eglash et al.~\cite{eglash2024computational} developed computational support for a community-based economy in Detroit. They explored this at three levels. At the microscale, AI apps specific to low-income artisanal labor were developed. These included AI for waste stream “upcycling”~\cite{stamps2025ubuntu}; for clothing design and other applications. At the mesoscale, they investigated AI for worker-owned e-delivery. And at the macroscale, they explored supports such as AI search applications that would redirect consumers to worker-owned businesses~\cite{robinson2024making}.

Outside the U.S. context,~\citet{nayebare2023interim} examined a decolonial approach to AI in the context of low-income African artisans. The platform (https://ubuntu-ai.net/) currently supports 400 artisans from Ghana, Kenya, Namibia, Nigeria, South Africa and Uganda. The uploaded images, bios and other information are used internally to develop AI applications that they are co-developing with the researchers, focusing primarily on assistance to their design and marketing process. Visitors to the platform can license images for use in generative AI, but only in direct negotiation with the contributing artisan (thus avoiding the extraction of overhead or transaction costs that occur with privately owned platforms like Etsy). Investing in inclusive transportation systems (continuing our example above) can reduce social disparities by improving access to underserved areas. For instance, extending transit services to low-income communities can connect residents to jobs and education, fostering upward mobility. A report by the Urban Institute notes that inclusive transport boosts regional equity and creates a more cohesive economy~\cite{stacy2020access}. Designing a lenient algorithmic management system can empower workers. For example, a study of platform delivery workers in Aarhus, a mid-sized Scandinavian city in Denmark, Kusk and Bossen~\cite{kusk2022working}, found that a lenient algorithmic management system that is not harsh, when implemented with no penalties or wage reductions, and embedded in a supportive ecosystem can empower workers. 

\noindent \textbf{Conditions and risks.} AI tools intended to support workers can also increase surveillance and control. Productivity gains may benefit platform owners without improving workers' autonomy or income. To address this, community-oriented applications require meaningful involvement of workers. Economic empowerment depends not only on  productivity but also on how economic gains, data ownership, licensing and decision-making power are distributed among workers, communities, and technology owners.

\subsection{\includegraphics[width=0.045\textwidth]{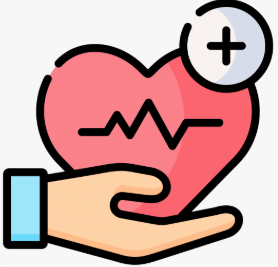} Disparities in Healthcare}

\noindent \textbf{Barriers.} Healthcare disparities persist due to systemic challenges that undermine equitable access, quality, and outcomes for vulnerable populations. While generative AI has significantly expanded its potential in clinical care, research, and training, it also presents substantial challenges around privacy and data security, transparency and interpretability, equity in outcomes, and model evaluation and validation~\cite{shanmugam2025generative}.

A major barrier lies in the unequal distribution of healthcare resources, such as clinics, hospitals, and specialized services~\cite{naylor2019geographic}. Rural and underserved urban areas often lack sufficient healthcare infrastructure, leaving residents with limited or no access to timely care~\cite{weinhold2014understanding}. These geographic disparities are compounded by workforce shortages~\cite{michaeli2024healthcare}, particularly in primary care and specialty fields, which disproportionately affect low-income and minority communities.
Another significant challenge is the prevalence of socioeconomic and cultural barriers that inhibit access to care. Financial constraints, such as the inability to afford insurance premiums, copayments, or out-of-pocket costs, prevent many individuals from seeking necessary treatment and navigating systems to address these challenges~\cite{patel2016social}. Additionally, language differences, mistrust of the healthcare system, and cultural misalignment between providers and patients contribute to communication gaps and suboptimal care. Structural biases and discrimination within healthcare systems further exacerbate disparities, resulting in unequal treatment and poorer health outcomes for marginalized groups, including racial and ethnic minorities, LGBTQ+ individuals, and people with disabilities~\cite{nass2024unequal}. These challenges collectively perpetuate cycles of poor health and limited access, underscoring the need for systemic reforms to address the root causes of healthcare inequities.

\begin{figure}[h]
\vskip -0.1in
\begin{tcolorbox}[width=.95\linewidth, colframe=black, colback=orange!10, boxsep=0mm, boxrule=1.5pt, arc=3mm]
\it \small Mateo has a chronic condition and needs a follow-up appointment. The clinic has an opening tomorrow, but getting there requires two buses and missing a work shift. Paying for the visit would leave less money for rent and food. Thus, copayments and transport costs make it difficult to attend appointments consistently, even when he knows he needs care. 
\end{tcolorbox}
\vskip -0.1in
\caption{\small Financial, geographic and work-related constraints can prevent access to needed healthcare.}
\vskip -0.1in
\label{fig:vignette_health}
\end{figure}

\noindent \textbf{Opportunities.} In the situation for Mateo (Fig~\ref{fig:vignette_health}), access to care depends on affordability, transportation and work schedules. AI can support care navigation: help patients identify services and financial assistance that fit these constraints, alongside institutional efforts to identify gaps in healthcare provision. Emerging systems have been combining automated resource matching with human navigation support~\cite{Chen2024,doi:10.1177/10732748251387383}.

Beyond helping patients navigate, predictive and decision-support AI can may help institutions in identifying healthcare needs and informing resource allocation. One application is leveraging AI to identify and address gaps in healthcare infrastructure and workforce distribution. Predictive models can analyze population data to pinpoint areas with the greatest unmet needs, enabling policymakers and healthcare organizations to allocate resources more effectively. For example, AI tools can map underserved regions lacking primary care providers or specialty services and guide the establishment of clinics or mobile health units~\cite{maleki2024role}. Another opportunity lies in using AI to provide targeted education and training for healthcare practitioners~\cite{rasouli2024role}, which is especially valuable in regions where medical expertise is limited.

AI-driven solutions can also bridge socioeconomic and cultural barriers to care, for instance through real-time translation tools, while imperfect, have been found to facilitate communication and support diagnostic processes~\cite{kreienbrinck2025usability}. Furthermore, AI systems can analyze social determinants of health such as income, housing, and employment status to offer tailored interventions and connect patients to community resources that address underlying barriers to health~\cite{craig2021leveraging}. Virtual health assistants and telemedicine platforms, powered by AI, can expand access to care in remote or underserved areas, making it easier for patients to receive timely medical advice without geographic or financial constraints~\cite{kuziemsky2019role}.

Integrating AI into clinical decision-making for healthcare providers can reduce biases and improve the quality of care for marginalized groups~\cite{cross2024bias}. But its effects depend on the choice of prediction targets, training data, and implementation~\citet{obermeyer2019dissecting}. 

AI models trained on diverse datasets can help clinicians make more accurate diagnoses and treatment plans, minimizing the impact of implicit biases that often contribute to health inequities. Additionally, AI tools such as those offered by TailorMed (https://tailormed.co/) can streamline administrative tasks, such as processing insurance claims, navigating financial support for patients or managing patient records, freeing up resources and reducing costs that disproportionately burden low-income patients~\cite{kaltwasser2022ai}. 

\noindent \textbf{Conditions and risks.} AI systems may underestimate healthcare needs when data or prediction targets reflect unequal care access. They may also reinforce existing stereotypes, ~\citet{obermeyer2019dissecting} found that a healthcare allocation algorithm underestimated Black patients' medical needs by using healthcare spending as a proxy for illness. Additionally, translation and navigation errors can also misdirect patients, and collecting sensitive health and socioeconomic information raises privacy concerns. Finally, data-center operations generate environmental externalities through energy consumption and air pollution,  may disproportionately affect communities~\cite{muller2026measuring}. Therefore, deployment requires evaluation across patient groups, clinical oversight, and accessible routes to human assistance.

\subsection{\includegraphics[width=0.045\textwidth]{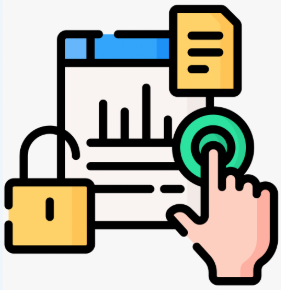} Limited Accessibility and Lack of Trust in the System}

\noindent \textbf{Barriers.} Accessibility barriers to bureaucratic processes and institutional systems often exclude underprivileged populations, creating additional hurdles for those already struggling to navigate complex AI infrastructures~\cite{doyle2017weapons}. Additionally, the rise of conspiracy theories~\cite{douglas2017psychology} and political polarization~\cite{iyengar2019origins} amplifies mistrust and hinders public confidence in digital systems. These challenges are compounded by the lack of inclusive design in technological systems, which often overlook the needs of marginalized communities~\cite{costanza2020design, zastrow2019china}. Additionally, the digital divide stemming from disparities in education, income, and infrastructure reinforces systemic inequalities, leaving several underprivileged communities without the tools to engage meaningfully with technology~\cite{van2006digital, dimaggio2001second, robinson2015digital}. 

Inconsistent transportation services and limited accessibility negatively impact individuals with disabilities, senior citizens, and low-income groups, creating frustration and a lack of trust in the system. Inadequate infrastructure results in significant social exclusion for vulnerable populations. A study by the National Council on Disability~\cite{modicamore2022economic} identifies how the systemic lack of accessible infrastructure perpetuates barriers to mobility and autonomy~\cite{kapsalis2024disabled}. Further, research shows that traditional transportation models often focused narrowly on job accessibility and travel times—overlook the broader social and emotional costs experienced by low-income populations. These models fail to capture the daily stress, unpredictability, and relational burdens caused by unreliable or unstable transportation systems~\cite{lowe2016conceptual}.

\begin{figure}[h]
\vskip -0.1in
\begin{tcolorbox}[width=.95\linewidth, colframe=black, colback=orange!10, boxsep=0mm, boxrule=1.5pt, arc=3mm]
\it \small Denise opens a letter saying her benefits renewal is due next week. The form asks for monthly income, but her hours change and she does not know what amount to enter. She calls them during lunch break but no one answers. That evening, she reads the form again, worried that a mistake could interrupt the benefits access her family needs.
\end{tcolorbox}
\vskip -0.1in
\caption{\small Complex/confusing procedures and limited access to assistance can reduce confidence in essential services.}
\vskip -0.1in
\label{fig:vignette_access}
\end{figure}

\noindent \textbf{Opportunities.} Denise's situation illustrates the need for clear guidance and accessible assistance when navigating essential services. AI tools could help explain requirements, identify relevant support, and prepare applications, while providing routes to verify uncertain guidance and reach a human adviser.

Focusing on universal design principles and advanced technologies opens opportunities to make these systems more inclusive and trustworthy. Features like real-time transit tracking and AI-driven route planning can improve accessibility, reliability, and user satisfaction. A study by the World Economic Forum outlines how smart transportation systems enhance inclusivity by integrating real-time updates and predictive scheduling~\cite{moavenzadeh2018designing}. 

Beyond transportation, AI can serve as a powerful tool to navigate bureaucratic processes, such as social welfare, housing, and healthcare systems. For instance, AI could help individuals identify welfare programs and understand eligibility, but it is important to note that they may also increase administrative burdens and exclusion without adequate oversight and recourse~\cite{eubanksautomating}. These systems can help connect people to verified information about resources in their communities, reducing misinformation and fostering trust~\cite{pennycook2019fighting, vraga2017leveraging}. Moreover, the development of low-resource AI models that operate efficiently on mobile devices without requiring Wi-Fi can bridge the digital divide, ensuring underprivileged populations are not excluded from technological advancements~\cite{birhane2019algorithmic}. To further build trust and encourage adoption, providing accessible training on how to protect oneself from the pitfalls of technology, while harnessing its potential can create a positive perception of AI~\cite{warschauer2003technology}. For example, digital literacy and data privacy efforts can empower users and increase their confidence to engage with AI systems. Therefore, these applications should improve access to services, reduce administrative burden, and increase availability of reliable human assistance when automated systems fail.


\noindent \textbf{Conditions and risks.} AI navigation tools although helpful, can provide incorrect or outdated guidance on eligibility, documentation and deadlines related to applications/requests, etc. Michigan's MiDAS unemployment system (\url{https://airisk.mit.edu/ai-incidents/373-michigan-s-unemployment-benefits-algorithm-midas-issued}) illustrates how erroneous automated fraud detection can cause financial hardship, underscoring the need for human oversight and procedural fairness. Inaccessible interfaces or replacing human assistance with automated systems may create further barriers. Trust thus depends on reliable information, clear communication and verification of guidance.

\section{AI-Induced Poverty Concerns}
\label{sec:ai_poverty}


\begin{table*}[t]
\centering
\small
\begin{tabular}{
@{}
>{\raggedright\arraybackslash}p{0.10\textwidth}
>{\raggedright\arraybackslash}p{0.25\textwidth}
>{\raggedright\arraybackslash}p{0.35\textwidth}
>{\raggedright\arraybackslash}p{0.23\textwidth}
@{}
}
\toprule
\textbf{Concern} &
\textbf{Mechanism} &
\textbf{Potential consequences} &
\textbf{Opportunities} \\
\midrule

Widening socio-economic gaps &

Unequal access, concentrated ownership, and performance
differences across socioeconomic contexts
&

Benefits may only work for better-resourced groups, while low-income communities receive less support and have limited influence over its development. &

Affordable access, evaluation in low-income contexts, community involvement, and equitable benefit distribution. \\
\midrule

Systemic bias &
Historical inequalities enter data and influence decisions. Aggregate performance can obscure unequal outcomes
&
Needs/support may be underestimated or misallocated, reinforcing exclusion from healthcare, housing, education and credit services. 

&

Context-sensitive design, subgroup audits, continuous monitoring, and accessible reviews. \\
\midrule
Job displacement & Automation replaces tasks. Implementation can increase managerial control 
&
Workers may lose income or bargaining power,
with consequences for resources and care. Retraining may impose additional costs. 
&
Worker involvement, accessible training, transition support, and evaluation of job quality. \\

\bottomrule
\end{tabular}
\caption{Mechanisms through which AI may create or deepen
poverty-related disadvantages and opportunities.
Consequences depend on design and institutional implementation.}
\label{tab:ai_induced_inequalities}
\end{table*}

While AI development holds significant promise for addressing poverty, it also carries the risk of deepening existing inequalities and introducing new forms of exclusion. As AI technologies become more integrated into public and private systems, concerns have emerged about their role in widening the socio-economic divide, reinforcing systemic biases, and displacing vulnerable workers. These unintended consequences can undermine the very goals that AI-driven solutions aim to achieve, especially when they are designed without input from affected communities or deployed in contexts with limited oversight. In the above sections, we discussed application-specific risks within each domain. However, several concerns cut across these areas. Here, we examine three critical areas: (1) the potential for AI to exacerbate socio-economic gaps, (2) the persistence of bias in algorithmic systems, and (3) the potential implications of automation on employment. 

\subsection{\includegraphics[width=0.045\textwidth]{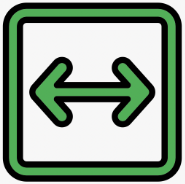} Widening Socioeconomic Gaps and Concentration of Economic Power}


\noindent \textbf{Mechanism and risks.} The unequal distribution of technological advancements and the centralized deployment of AI can widen existing inequalities between privileged and underprivileged communities~\cite{xiao2024bridging,dizikes2022automation}. A critical gap persists between technology developers and the needs of underprivileged populations, leading to solutions that often fail to address their realities~\cite{jakobsen2023literature,alsaleh2024impact}. Economies of scale in AI development can reinforce market concentration~\cite{korinek2025concentrating} and concentrated wealth can translate into political and institutional influence~\cite{winters2011oligarchy}. These can shape whose interests guide technological innovation. Consequently, productivity gains from AI may disproportionately benefit capital owners rather than workers~\cite{acemoglu2025simple}, widening socioeconomic inequalities~\cite{mihalcea2025ai,laforge2024bridging,widder2023open}. Furthermore, excluding diverse perspectives from AI training can reinforce biases~\cite{talati2021artificial,borah2024towards,ma2025racial}, while inadequate education and limited digital infrastructure restrict access to these technologies~\cite{zou2025digital}. The lack of robust regulations further exacerbates these inequalities~\cite{trotsyuk2023stronger}. AI's contribution to poverty alleviation should therefore be evaluated through the distribution of economic benefits and institutional power.

Building and deploying AI models is an expensive endeavor~\cite{cottier2024rising, emma2020energy} thus, it is not surprising to see that a majority of AI research and development takes place in resource-rich communities, for example, university labs and industry setups in the Global West and China. Since humans are likely to innovate based on the problems with which they are most familiar, the design process, data collection, and issues addressed represent the perspective of the AI developers. The ratio of people involved in AI innovation to the rest of the global population is small and homogeneous. According to~\citet{mihalcea2025ai}, they possess life experiences of Western, Educated, Industrialized, Rich, and Democratic (WEIRD~\cite{henrich2010weirdest}) people. Therefore, we see these characteristics in the AI technology we interact with every day. For example, the development and use of AI models in English is most popular, cheaper, and has the best performance compared to other languages~\cite{ahia2023all, pava2025mind, ahuja2023mega, nwatu2025uplifting} and these tools are mostly accessible to people who have access to stable electricity and Internet access~\cite{robinson2015digital}. 

However, these models are marketed to the global community and adopted by corporations and governing bodies that preside over communities with different needs than those envisioned by the AI model developers. Therefore, a disconnect exists between the developers (those with resources and power to build and design an AI solution for a problem envisioned from their point of view) and the end users (those with less resources who rely on decisions made for them by those in power and are normally not invited to give constructive input during ideation or development processes)~\cite{bircan2025unmasking, broussard2018artificial}. These end users feel the brunt of the impact of these technologies, yet have little say in how these solutions are developed~\cite{schneider2020locked, obermeyer2019dissecting}. For example, we see this dynamic in AI models deployed to improve worker efficiency in industries and increase profit for stakeholders. At the same time, overlooking employee needs for a safer work environment and devaluing crucial human experiences~\cite{lecher2019amazon, park2021human}. We also see this dynamic in AI performance inequality, where models perform worse for certain communities whose culture, income, language, or beliefs differ from those of the developers~\cite{nwatu2023bridging, borah2025mind, borah2026belief}. When the requirements for accessing AI continue to increase, with no solutions for those with fewer resources, the digital divide is further widened by AI.

\noindent \textbf{Opportunities.} The digital divide can be reduced when developers work to incorporate community needs from the perspective of the end users. While researchers engaged in AI model design may not experience poverty, they can seek to understand the issues that lower-income communities face when using AI by conducting adequate user studies. Participatory design is an HCI framework that encourages the addition of end users from low-represented communities to join the model design teams as domain experts. They share their experiences and can help toward building the best solutions that will solve their issues~\cite{delgado2023participatory, birhane2022power, parthasarathy2024participatory}. By adopting a user-first approach as opposed to a create-first approach, we can improve the technology development process and design AI models that sustainably solve societal problems. CVQA~\cite{romero2024cvqa} and World Cuisines~\cite{winata2025worldcuisines} are excellent examples of leveraging participatory design principles in cultural dataset development. Beyond dataset development, participatory approaches can shape the objectives and design of AI applications. For example, stakeholder involvement in food-donation matching through WeBuildAI~\cite{lee2019webuildai}, co-design of AI tools with gig workers~\cite{zhang2023stakeholder} and community-driven machine translation for African languages led by Masakhane~\cite{nekoto2020participatory}. But, participation alone does not reduce inequalities in ownership and economic power. So, arrangements for community ownership, governance, and equal distribution of economic benefits are crucial.

\subsection{\includegraphics[width=0.045\textwidth]{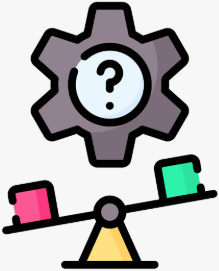} Systemic Bias and Algorithmic Fairness}

\noindent \textbf{Mechanism and risks.} Biases continue to create critical issues that hinder equitable outcomes in AI applications targeting poverty alleviation~\cite{curto2024ai}. Embedded biases in the AI pipeline, from training data to models and evaluation, often perpetuate systemic inequalities leading to the marginalization of vulnerable communities~\cite{locke2022preventing, ghasemi2024artificial}. Furthermore, algorithmic decisions can amplify existing disparities~\cite{paulus2020predictably}. The lack of stakeholder accountability in evaluating the disparate impacts of AI systems exacerbates the issue~\cite{post1985assessing, tambe2019artificial}. The underrepresented population that is hardly included in the data, design, and development process~\cite{igoe2021algorithmic} are the most impacted, which leads to a lack of trust in AI systems~\cite{lee2021included, kozak2024sociodemographic}. For example, in genomics, approximately 80\% of collected data represents Caucasian populations, leading to algorithms that are less accurate for underrepresented groups~\cite{igoe2021algorithmic}. Furthermore, as discussed by healthcare allocation algorithms and automated unemployment administration (MiDAS) in Section~\ref{sec:poverty_sol}, biases can originate from prediction targets, institutional objectives, and implementation, rather than training data alone.

Many AI models are created to replace systems previously handled by humans. To train these models, the data is generated by expert humans. Experts hand these tasks to the models to help them learn what factors lead to successful completion. While models learn patterns from the data and become excellent at performing these tasks, they also pick up the biases, hidden contexts, and beliefs of the humans/institutions whose data was used in training~\cite{favaretto2019big, borah2026belief}. Unfortunately, when the models are used to cater to a market with a different context from what was captured in the data, problems arise. For example, a financial institution may have historically approved loans for groups considered creditworthy by its financial experts. An AI model trained on these decisions may learn the experts’ assumptions and apply them to applicants in new regions. Factors such as neighborhood, education, gender, or income may then become barriers to loan approval, even when those assumptions do not fit the new context~\cite{quillian2020racial, hajian2012methodology, zou2023ai}. In situations where these factors could be adapted to suit the context at hand, these models struggle to generalize~\cite{yang2024generalizability}. Most of these processes are built on assumptions, some of which are fair, unfair, or only applicable in certain contexts. But since most competent models today are complex and lack interpretability, it is often difficult to distinguish what factors have been learned as biases~\cite{hassija2024interpreting}. In turn, this decreases the likelihood of removing or reducing the effect of these factors. 

\noindent \textbf{Opportunities.} Researchers need to understand the assumptions underlying the processes they wish to model and ensure that they fit the end goal of the user. This can be achieved by including domain experts during the early phases of model design. Foundation models; large pretrained models that are fine-tuned for applications on different downstream tasks, are trained on a lot of data from different sources. However, the nature and source of the data are often not made publicly available~\cite{mitchell2019model}. Publicly accessible datasets and dataset statistics help developers and users reason and make informed decisions about how much trust to give to an AI model’s inferences. Since datasets can never be all-encompassing and AI models are not perfect, it is important to have periodic comprehensive evaluations with respect to the user's needs to ensure that the model is still aligned with the set end goals~\cite{nwatu2023bridging, shah2024need}. Policies should be enacted to incentivize developers of AI models to share information about training data, market models according to the corresponding context, and perform comprehensive evaluations that are reflective of the customer needs (with respect to culture, income status, age, gender, and race)~\cite{borah2025towards, o2024gender, vaidya2025mitigating, borah2026whose}.

Additionally, algorithmic auditing frameworks can play an important role in ensuring fairness and accountability by systematically identifying and mitigating biases in AI systems~\cite{raji2019actionable}. These frameworks should be complemented by tools that enable continuous testing and bias correction throughout the system lifecycle~\cite{bellamy2019ai}. Furthermore, inclusion of diverse perspectives in algorithm design is pivotal to creating equitable systems that account for diverse social and cultural contexts~\cite{passi2019problem}. 

Educating users about AI’s capabilities and limitations is also very important to combat and foster informed engagement with AI technologies~\cite{cardona2023artificial, wang2024artificial, theophilou2023learning}. Thus, combining transparent data practices, robust auditing, inclusive design, and user education can lead to technically advanced and socially responsible AI~\cite{karamolegkou2026nlp}. For example, recent studies have highlighted that participatory design approaches, where stakeholders from marginalized communities are actively involved in the development process, lead to AI systems that address unique needs and challenges~\cite{suresh2021framework, vertesi2019fairness}. Finally, technical evaluations should be complemented by assessments of whether affected individuals can identify, contest, and obtain meaningful remedies for erroneous decisions. 

\subsection{\includegraphics[width=0.045\textwidth]{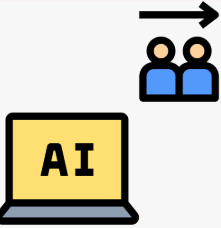} Job Displacement}
\noindent \textbf{Mechanism and risks.} AI-driven automation is expected to continue eliminating routine and repetitive tasks, displacing workers particularly in industries such as manufacturing, finance, healthcare, and retail~\cite{pandey2024ai}. This shift has disproportionately affected low-wage and middle-class jobs while increasing the demand for high-skilled jobs centered around AI, which intensifies wage polarization~\cite{autor2024applying}. Nevertheless, higher-paying jobs have also been displaced by the advent of AI automation, as demonstrated by the mass tech layoffs in the wake of the pandemic, particularly in 2022 and 2023~\cite{ccetin20248}. Similarly, a case study in China revealed that companies initially trained employees on AI to improve efficiency but later leveraged the resulting productivity gains as a rationale for layoffs, prioritizing cost reduction over workforce retention. This shift illustrates a broader trend where AI transitions from an augmentation tool to a means of worker surveillance and control~\cite{monod2024worker}. Moreover, insufficient re-skilling programs worsen the displacement effects on low-wage workers, increasing anxiety about job security and fueling skepticism toward AI’s growing role in traditional employment sectors~\cite{green2023oecd, lane2023impact}.

\noindent \textbf{Opportunities.} While job displacement trends remain uncertain, it is projected that AI will transform 60\% of jobs by 2023 while creating at least 78 million new ones~\cite{wef2025futurejobs}. As seen in past technological revolutions, AI is reshaping work by automating repetitive tasks while increasing the demand for critical thinking, problem-solving, and creativity. This shift shows that adaptive learning and lifelong education will be crucial, where individuals continuously acquire new skills to remain relevant in an AI-driven economy. Research suggests that AI can enhance worker productivity and career opportunities when implemented as an augmentative tool rather than a replacement mechanism, fostering job satisfaction and skill development~\cite{farhan2023impact}. Additionally, AI-driven platforms for re-skilling and job readiness can address workforce needs in underserved areas~\cite{challoumis2024harnessing}. To ensure a smoother transition for displaced workers, developing human-AI socio-technical systems that prioritize equity, worker protection, and sustainable career pathways will be essential.

Furthermore, governments and businesses must actively invest in vocational training and upskilling initiatives. Research shows that digital skills help protect workers from AI-induced job losses, ensuring they remain competitive in evolving industries~\cite{chen2022can}. As AI integration grows in sectors like healthcare and finance, the demand for human-AI collaboration is increasing, emphasizing the need for AI ethics, decision-making, and human-centered development.
In response to these challenges, policymakers and institutions worldwide have ramped up efforts to ensure the responsible deployment of AI and mitigate the risks of job displacement. Ethical frameworks such as the OECD AI Principles~\cite{broecke2023artificial} emphasize transparency, fairness, and accountability in AI-driven decision-making to ensure that AI-driven economic benefits are shared inclusively rather than exacerbating inequality. By fostering economic empowerment and protecting workers, these measures aim to strike a balance between technological advancement and social responsibility.

\begin{table*}[t]
\centering
\small
\begin{tabular}{
@{}
>{\raggedright\arraybackslash}p{0.14\textwidth}
>{\raggedright\arraybackslash}p{0.25\textwidth}
>{\raggedright\arraybackslash}p{0.31\textwidth}
>{\raggedright\arraybackslash}p{0.23\textwidth}
@{}
}
\toprule
\textbf{Shared priority} &
\textbf{Existing approaches} &
\textbf{Research directions} &
\textbf{Evaluation focus} \\
\midrule

Community participation &
Community-based research and advisory boards
\cite{israel1998, newman2011community}. &
Consultation with compensated and sustained co-design. Study community influences over data use and deployment. &
Decision-making influence, representation, compensation and sustained participation. \\
\midrule

Accessible design &

Offline tutoring prototypes \cite{pmlr-v273-hevia25a},
frameworks for access and technology sustainability
\cite{levesque2013patient,greenhalgh2017beyond}. &
Design for limited infrastructure and shared devices. Support human handoffs and continuity as circumstances can change. &
Completion, better comprehension, less costs, and interruptions in support. \\
\midrule

Evaluation and accountability &

Continuous evaluation \cite{shah2024need},
risk-management and review processes \cite{nist2023airmf}. &
Compare AI with existing services, track lasting benefits
and burdens, test whether review procedures reduce errors. &
Domain outcomes, disparities, added burdens,
resolution time, and restored access. \\
\midrule

Agency and control &

Actionable recourse \cite{ustun2019actionable},
collective data stewardship \cite{delacroix2019bottom}. 

&
Test feasible alternatives, correction and refusal,
study collective governance. 

&

Feasibility of choices, ability to contest,
influence over data use and switching costs. \\

\bottomrule
\end{tabular}
\caption{Shared priorities, existing approaches, and proposed
research directions across the five poverty-related domains.
Existing approaches provide foundations rather than evidence
of effectiveness across all domains.}
\label{tab:shared_priorities}
\end{table*}

\section{Shared Priorities and Research Directions}
\label{sec:ai_priorities}

We previously discussed five poverty-related barriers, that also actively interact: unstable housing can interrupt education, poor health can limit employment and difficulties in accessing transportation and services can further deepen material hardship. The risks identified in Section~\ref{sec:ai_poverty} inform four shared priorities: unequal access motivates accessible design; systemic bias and under-representation motivate community participation and evaluation and accountability; and concentrated power, job displacement, and reduced autonomy motivate agency and control. 

\subsection{\includegraphics[width=0.045\textwidth]{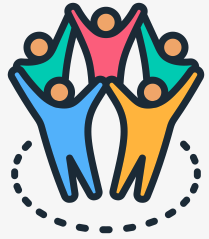} Community Participation}
One concrete research direction is to compare different forms of community involvement, from initial consultation to sustained, compensated co-design. Low-income communities, practitioners and researchers should work together to first define priorities. These efforts offer approaches to bring lived experiences and expertise into the problem definition, design and evaluation~\cite{israel1998}. These collaborations can be helpful in revealing hidden connections that may be overlooked. For example, access to healthcare may depend on employment and transportation. So, co-designing a healthcare navigation tool could involve testing whether its recommendations include transportation costs, work schedules and childcare responsibilities. Therefore, communities should not only provide feedback, but also influence which problems should be addressed and how solutions should be developed~\cite{sloane_Participation}. Future research should therefore investigate how sustained, compensated participation can change design decisions and whether resulting applications reflect the priorities of the communities~\cite{justice_costanza}. 

Another direction is studying community advisory groups with roles in reviewing uses of data, deployment and changes~\cite{newman2011community}. Community members could also help collect and interpret evidence about AI's benefits and burdens in everyday use~\cite{shen2021everyday}. These could reveal whether formal decision-making roles produce greater influence. Longer-term studies could also be performed to investigate how these partnerships remain important as community needs change. Crucially, sustaining these partnerships requires ensuring that community members are equitably compensated for their time and expertise throughout the research lifecycle~\cite{black2013beyond}.

\subsection{\includegraphics[width=0.045\textwidth]{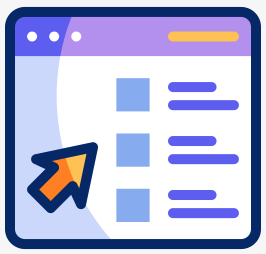} Accessible Design}
Accessibility means removal of barriers that prevent individuals from reaching essential resources. Across the five domains, accessibility depends on both the resources and effort required to use AI to obtain its benefits. Research on digital inequality shows that access to technology alone does not ensure people can use it effectively~\cite{Hargittai_2002}. One concrete direction is to create applications that can accommodate unreliable electricity/connectivity, shared devices, varying skills, language needs, and disabilities. 

Another research direction is to investigate whether AI tools can reduce the burden of moving between services and forms of assistance~\cite{herd2018administrative}. For example, a person seeking housing support may begin an AI application but need help from a caseworker to resolve missing documents or unclear eligibility requirements. Researchers can compare standalone tools with applications that support a handoff to a human provider. And then focus on how these arrangements reduce repeated explanations and the burden of navigation of complex requests.

Another concrete direction is to investigate whether AI tools help people maintain access as their circumstances change, sych as, changes in work hours, childcare or transportation~\cite{levesque2013patient}. Furthermore, longer-term evaluation should assess whether, with these changes, users avoid interruptions, costs or delays~\cite{greenhalgh2017beyond}.



\subsection{\includegraphics[width=0.045\textwidth]{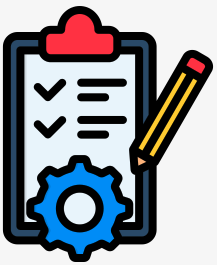} {Evaluation and Accountability}}

Evaluation should connect technical performance to outcomes that really matter. These include housing stability, independent learning, income, continuity of care, and successful access to services. Previous socio-technical research highlights the importance of evaluating algorithms within the institutions and practices that shape their effects~\cite{selbst2019fairness}. Therefore, a concrete research direction would be to evaluate benefits and burdens across domains. For example, evaluating a housing-assistance tool should measure whether applicants receive assistance, along with the time, costs and missed wages required to complete the process. Evaluation should also include people who cannot use or stop using the tool, to understand why it fails. Longitudinal studies that follow participants over time could test lasting outcomes, such as greater housing stability across groups, etc.

Another research direction is to evaluate whether accountability procedures resolve errors and consequences. For example, studies can measure how easily people report a problem, how quickly it is resolved, and whether access to support is easier. If incorrect AI guidance causes an applicant to miss a deadline, evaluation should examine whether review enables them to obtain assistance. Institutions should be accountable and keep users informed about request status~\cite{ai2023artificial}. 


\subsection{\includegraphics[width=0.045\textwidth]{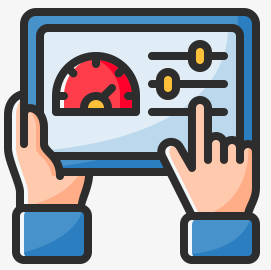} Agency and Control}

AI applications should expand people's choices while preserving their influence over decisions affecting their lives. Previous work has developed methods for actionable recourse~\cite{ustun2019actionable} and data trusts for collective negotiation over data use~\cite{delacroix2019bottom}. However, these approaches leave open if low-income individuals can realistically use and benefit from these services.

Community-led design provides a foundation to examine how technologies can distribute power and the interests they serve~\cite{costanzachock2020design}. Individuals should be able to understand recommendations, correct their information, decline assistance and seek human review without losing access to essential support. A concrete direction is to investigate whether the choices are feasible for low-income users. For example, a tool may recommend additional training without accounting for cost or additional time required. So, alternatives should account for these constraints. 

Control also has a collective dimension: workers and communities should have opportunities to influence how their data, knowledge and creative work are used. For example, studies can test whether users can transfer their records and maintain support when switching providers or when a service changes its terms or closes. These evaluations would help establish whether formal rights translate into real, practical control.



\section{Conclusion}

AI holds great potential to contribute to and complement existing poverty alleviation efforts. By enhancing systems for food/housing security, healthcare access, education, infrastructure, and civic engagement, AI technology can help dismantle persistent barriers, yet realizing this promise requires advances that are equitable, context‑aware, and ethically grounded, through collaborations that center underserved communities. Future research should prioritize co‑designing tools with these communities and rigorously evaluating them for unintended consequences, thereby bridging the gap between technical innovation and social policy. It should also deepen our understanding of the structural impacts that AI systems can have on equity and inclusion. Ultimately, AI's contribution should be assessed through sustained improvements in people's lives, equitable benefits and effectiveness relative to non-AI alternatives. In this way, AI can become a meaningful ally in reducing poverty and empowering communities.

\section*{Statement of Contributions}

Previous work on AI and poverty alleviation investigated research trends, mechanisms of impact, and institutional adoption~\cite{hr2022artificial, ghazinoory2025ai}. While most of the previous work has often focused on one discipline at a time, in our paper we contribute an interdisciplinary vision that connects five domains of poverty-related barriers with AI opportunities, potential harms, and  research priorities. Starting with a series of conversations among researchers spanning poverty studies, AI, social work, psychology, and health, alongside a literature review, we connect domain-specific challenges to requirements for community participation, accessible design, evaluation and accountability, and agency. This study therefore provides an interdisciplinary research agenda grounded in the constraints faced by (primarily U.S.) low-income communities.

\section*{Acknowledgments}

The workshop that laid the foundation for this collaboration was hosted by the AI Laboratory at the University of Michigan, and we are grateful for its generous support. We also extend our thanks to Aurelia Bunescu and Christina Certo for their assistance with the workshop and brainstorming sessions.
\bibliography{main, custom}

@book{worldbank2024poverty,
  author    = {{World Bank}},
  title     = {Poverty, Prosperity, and Planet Report 2024: Pathways Out of the Polycrisis},
  year      = {2024},
  publisher = {World Bank},
  address   = {Washington, DC},
  doi       = {10.1596/978-1-4648-2123-3},
  url       = {https://www.worldbank.org/en/publication/poverty-prosperity-and-planet}
}

@misc{canning2026poverty,
  author       = {Canning, Tom},
  title        = {Poverty rates in OECD countries as of 2023},
  year         = {2026},
  month        = feb,
  day          = {13},
  howpublished = {Statista},
  url          = {https://www.statista.com/statistics/233910/poverty-rates-in-oecd-countries/},
  note         = {Accessed September 29, 2026}
}

@article{rodems2020many,
  title={Many of the kids are not alright: Material hardship among children in the United States},
  author={Rodems, Richard and Shaefer, H Luke},
  journal={Children and Youth Services Review},
  volume={112},
  pages={104767},
  year={2020},
  publisher={Elsevier}
}

@article{iceland2021poverty,
  title={Poverty and the incidence of material hardship, revisited},
  author={Iceland, John and Kovach, Claire and Creamer, John},
  journal={Social Science Quarterly},
  volume={102},
  number={1},
  pages={585--617},
  year={2021},
  publisher={Wiley Online Library}
}

@misc{worldpopulationreview2025gini,
  author       = {{World Population Review}},
  title        = {Gini Coefficient by Country 2025},
  year         = {2025},
  howpublished = {World Population Review},
  url          = {https://worldpopulationreview.com/country-rankings/gini-coefficient-by-country}
}

@article{cooney2022material,
  title={Material hardship and well-being of US households at the end of 2021},
  author={Cooney, Patrick and Shaefer, H Luke and Jubaed, Samiul},
  journal={Poverty Solutions at the University of Michigan},
  year={2022}
}

@article{eglash2024computational,
  title={Computational reparations as generative justice: Decolonial transitions to unalienated circular value flow},
  author={Eglash, Ron and Robinson, Kwame P and Bennett, Audrey and Robert, Lionel and Garvin, Mathew},
  journal={Big Data \& Society},
  volume={11},
  number={1},
  pages={20539517231221732},
  year={2024},
  publisher={SAGE Publications Sage UK: London, England}
}

@article{moser1998asset,
  title={The asset vulnerability framework: reassessing urban poverty reduction strategies},
  author={Moser, Caroline ON},
  journal={World development},
  volume={26},
  number={1},
  pages={1--19},
  year={1998},
  publisher={Elsevier}
}

@article{bunders2022feasibility,
  title={The feasibility of platform cooperatives in the gig economy},
  author={Bunders, Damion Jonathan and Arets, Martijn and Frenken, Koen and De Moor, Tine},
  journal={Journal of Co-operative Organization and Management},
  volume={10},
  number={1},
  pages={100167},
  year={2022},
  publisher={Elsevier}
}

@article{darling2010flat,
  title={The flat world and education: How America's commitment to equity will determine our future},
  author={Darling-Hammond, Linda},
  journal={Christopher H. Tienken, EdD},
  pages={33},
  year={2010}
}

@techreport{wef2020schools,
  author      = {{World Economic Forum}},
  title       = {Schools of the Future: Defining New Models of Education for the Fourth Industrial Revolution},
  institution = {World Economic Forum},
  year        = {2020},
  month       = jan,
  url         = {https://www.weforum.org/publications/schools-of-the-future-defining-new-models-of-education-for-the-fourth-industrial-revolution/}
}

@article{celepkolu2024unlocking,
  title={Unlocking hearts and minds: the transformative power of AI-enhanced high-dose tutoring},
  author={Celepkolu, Mehmet and Hamilton, Jennifer},
  journal={NORC at the University of Chicago. Available online at: https://www. norc. org (Accessed February 25, 2026)[Google Scholar]},
  year={2024}
}

@article{wu2024leveraging,
  title={Leveraging Modern Machine Learning to Improve Early Warning Systems and Reduce Chronic Absenteeism in Early Childhood. EdWorkingPaper No. 24-1081.},
  author={Wu, Tiffany and Weiland, Christina},
  journal={Annenberg Institute for School Reform at Brown University},
  year={2024},
  publisher={ERIC}
}

@article{cameron2024making,
  title={The making of the “good bad” job: How algorithmic management manufactures consent through constant and confined choices},
  author={Cameron, Lindsey D},
  journal={Administrative Science Quarterly},
  volume={69},
  number={2},
  pages={458--514},
  year={2024},
  publisher={Sage Publications Sage CA: Los Angeles, CA}
}

@article{zajko2021conservative,
  title={Conservative AI and social inequality: conceptualizing alternatives to bias through social theory},
  author={Zajko, Mike},
  journal={Ai \& Society},
  volume={36},
  number={3},
  pages={1047--1056},
  year={2021},
  publisher={Springer}
}

@article{kassam2022algorithmic,
  title={Algorithmic racial discrimination: A social impact approach},
  author={Kassam, Alysha and Marino, Patricia},
  journal={Feminist Philosophy Quarterly},
  volume={8},
  number={3/4},
  year={2022}
}

@article{monod2024worker,
  title={From worker empowerment to managerial control: The devolution of AI tools' intended positive implementation to their negative consequences},
  author={Monod, Emmanuel and Mayer, Anne-Sophie and Straub, Detmar and Joyce, Elisabeth and Qi, Jiayin},
  journal={Information and Organization},
  volume={34},
  number={1},
  pages={100498},
  year={2024},
  publisher={Elsevier}
}

@article{arora2025creative,
  title={Creative data justice: a decolonial and indigenous framework to assess creativity and artificial intelligence},
  author={Arora, Payal},
  journal={Information, Communication \& Society},
  volume={28},
  number={13},
  pages={2231--2247},
  year={2025},
  publisher={Taylor \& Francis}
}

@article{robinson2021authente,
  title={Authente-Kente: Enabling authentication for artisanal economies with deep learning},
  author={Robinson, Kwame Porter and Eglash, Ron and Bennett, Audrey and Nandakumar, Sansitha and Robert, Lionel},
  journal={Ai \& Society},
  volume={36},
  number={1},
  pages={369--379},
  year={2021},
  publisher={Springer}
}

@article{robinson2024making,
  title={Making exploratory search engines using qualitative case studies: a mixed method implementation using interviews with Detroit artisans},
  author={Robinson, Kwame Porter and Garvin, Matthew and Eglash, Ron and Robert, Lionel and Guzdial, Mark and Bennett, Audrey},
  journal={Journal of Integrated Global STEM},
  volume={1},
  number={1},
  pages={15--32},
  year={2024},
  publisher={De Gruyter}
}

@inproceedings{nayebare2023interim,
  title={Interim report for Ubuntu-AI: A bottom-up approach to more democratic and equitable training and outcomes for machine learning},
  author={Nayebare, Micheal and Eglash, Ron and Kimanuka, Ussen and Baguma, Rehema and Mounsey, Joshua and Ciira, Wa Maina},
  year={2023},
  organization={Conference: Democratic Inputs for AI}
}

@article{kusk2022working,
  title={Working with Wolt: an ethnographic study of lenient algorithmic management on a food delivery platform},
  author={Kusk, Kalle and Bossen, Claus},
  journal={Proceedings of the ACM on Human-Computer Interaction},
  volume={6},
  number={GROUP},
  pages={1--22},
  year={2022},
  publisher={ACM New York, NY, USA}
}

@article{patel2016social,
  title={Social determinants of health, cost-related non-adherence, and cost-reducing behaviors among adults with diabetes: findings from the National Health Interview Survey},
  author={Patel, Minal R and Piette, John D and Resnicow, Kenneth and Kowalski-Dobson, Theresa and Heisler, Michele},
  journal={Medical care},
  volume={54},
  number={8},
  pages={796},
  year={2016}
}

@article{nass2024unequal,
  title={Unequal treatment revisited: The current state of racial and ethnic disparities in health care: Proceedings of a workshop},
  author={Nass, Sharyl J and Alper, Joe and Amankwah, Francis K},
  year={2024},
  publisher={National Academies Press (US)}
}

@article{vraga2017leveraging,
  title={Leveraging institutions, educators, and networks to correct misinformation: A commentary on Lewandosky, Ecker, and Cook.},
  author={Vraga, Emily K and Bode, Leticia},
  year={2017},
  publisher={Elsevier Science}
}

@inproceedings{borah2024towards,
  title={Towards implicit bias detection and mitigation in multi-agent llm interactions},
  author={Borah, Angana and Mihalcea, Rada},
  booktitle={Findings of the Association for Computational Linguistics: EMNLP 2024},
  pages={9306--9326},
  year={2024}
}

@article{bircan2025unmasking,
  title={Unmasking inequalities of the code: Disentangling the nexus of AI and inequality},
  author={Bircan, Tuba and {\"O}zbilgin, Mustafa F},
  journal={Technological Forecasting and Social Change},
  volume={211},
  pages={123925},
  year={2025},
  publisher={Elsevier}
}

@article{curto2024ai,
  title={Are AI systems biased against the poor? A machine learning analysis using Word2Vec and GloVe embeddings},
  author={Curto, Georgina and Jojoa Acosta, Mario Fernando and Comim, Flavio and Garcia-Zapirain, Bego{\~n}a},
  journal={AI \& society},
  volume={39},
  number={2},
  pages={617--632},
  year={2024},
  publisher={Springer}
}

@article{vaidya2025mitigating,
  title={Mitigating Bias in AI Decision-Making through Inclusive Governance Policies},
  author={Vaidya, Sahaj},
  journal={Ethics in the Age of AI: Navigating Politics and Security},
  pages={66},
  year={2025},
  publisher={Ethics International Press}
}

@InProceedings{pmlr-v273-hevia25a,
  title = 	 {Towards an Efficient, Customizable, and Accessible AI Tutor},
  author =       {Hevia, Juan Segundo and Arredondo, Facundo and Kumar, Vishesh},
  booktitle = 	 {Proceedings of the Innovation and Responsibility in AI-Supported Education Workshop},
  pages = 	 {250--254},
  year = 	 {2025},
  editor = 	 {Wang, Zichao and Woodhead, Simon and Ananda, Muktha and Mallick, Debshila Basu and Sharpnack, James and Burstein, Jill},
  volume = 	 {273},
  series = 	 {Proceedings of Machine Learning Research},
  month = 	 {03 Mar},
  publisher =    {PMLR},
  url = 	 {https://proceedings.mlr.press/v273/hevia25a.html}
}

@article{Chen2024, 
author = {Fenghao Chen and Tu Lan and Jie Liang and Ronghui Zhang},
title = {Toward bridging gaps in patient navigation: A study on the adoption of artificial intelligence technologies},
year = {2024},
journal = {Medicine Advances},
volume = {2},
number = {3},
pages = {274-283},
url = {https://www.sciopen.com/article/10.1002/med4.76},
doi = {10.1002/med4.76}
}

@article{doi:10.1177/10732748251387383,
author = {Dinesh Pal Mudaranthakam and Allison Makovec and Rachel Forcino and Isuru Ratnayake and Sam Pepper and Stephanie Sherode and Karin Denes-Collar and Anthony D. Sung},
title ={A Hybrid Technology-Enabled Financial Navigation Model to Combat Financial Toxicity in Cancer Care},
journal = {Cancer Control},
volume = {32},
number = {},
pages = {10732748251387383},
year = {2025},
doi = {10.1177/10732748251387383},
URL = {
        https://doi.org/10.1177/10732748251387383
},
eprint = { 
        https://doi.org/10.1177/10732748251387383
}
}

@article{green2023oecd,
  title={OECD employment outlook 2023: artificial intelligence and the labour market},
  author={Green, A and Salvi del Pero, A and Verhagen, A},
  journal={Paris, France: Organisation for Economic Co-operation and Development. See https://www. oecd-ilibrary. org/employment/oecd-employment-outlook-2023\_08785bba-en.[Google Scholar]},
  pages={103--127},
  year={2023}
}

@inproceedings{karamolegkou2026nlp,
  title={NLP for social good: A survey and outlook of challenges, opportunities and responsible deployment},
  author={Karamolegkou, Antonia and Borah, Angana and Cho, Eunjung and Choudhury, Sagnik Ray and Galletti, Martina and Gupta, Pranav and Ignat, Oana and Kargupta, Priyanka and Kotonya, Neema and Lamba, Hemank and others},
  booktitle={Proceedings of the 19th Conference of the European Chapter of the Association for Computational Linguistics (Volume 1: Long Papers)},
  pages={5110--5170},
  year={2026}
}

@inproceedings{zhang2023stakeholder,
  title={Stakeholder-centered AI design: Co-designing worker tools with gig workers through data probes},
  author={Zhang, Angie and Boltz, Alexander and Lynn, Jonathan and Wang, Chun-Wei and Lee, Min Kyung},
  booktitle={Proceedings of the 2023 chi conference on human factors in computing systems},
  pages={1--19},
  year={2023}
}

@article{lee2019webuildai,
  title={WeBuildAI: Participatory framework for algorithmic governance},
  author={Lee, Min Kyung and Kusbit, Daniel and Kahng, Anson and Kim, Ji Tae and Yuan, Xinran and Chan, Allissa and See, Daniel and Noothigattu, Ritesh and Lee, Siheon and Psomas, Alexandros and others},
  journal={Proceedings of the ACM on human-computer interaction},
  volume={3},
  number={CSCW},
  pages={1--35},
  year={2019},
  publisher={ACM New York, NY, USA}
}

@inproceedings{ustun2019actionable,
  title={Actionable recourse in linear classification},
  author={Ustun, Berk and Spangher, Alexander and Liu, Yang},
  booktitle={Proceedings of the conference on fairness, accountability, and transparency},
  pages={10--19},
  year={2019}
}

@article{borah2026belief,
  title={Belief-Sim: Towards Belief-Driven Simulation of Demographic Misinformation Susceptibility},
  author={Borah, Angana and Khan, Zohaib and Mihalcea, Rada and P{\'e}rez-Rosas, Ver{\'o}nica},
  journal={arXiv preprint arXiv:2603.03585},
  year={2026}
}

@inproceedings{borah2025mind,
  title={Mind the (belief) gap: Group identity in the world of LLMs},
  author={Borah, Angana and Houalla, Marwa and Mihalcea, Rada},
  booktitle={Findings of the Association for Computational Linguistics: ACL 2025},
  pages={18441--18463},
  year={2025}
}

@article{delacroix2019bottom,
  title={Bottom-up data trusts: Disturbing the ‘one size fits all’approach to data governance},
  author={Delacroix, Sylvie and Lawrence, Neil D},
  journal={International data privacy law},
  volume={9},
  number={4},
  pages={236--252},
  year={2019},
  publisher={Oxford University Press}
}

@article{ai2023artificial,
  title={Artificial intelligence risk management framework (AI RMF 1.0)},
  author={AI, NIST},
  journal={URL: https://nvlpubs. nist. gov/nistpubs/ai/nist. ai},
  volume={1},
  number={0},
  pages={0--1},
  year={2023}
}

@article{greenhalgh2017beyond,
  title={Beyond adoption: a new framework for theorizing and evaluating nonadoption, abandonment, and challenges to the scale-up, spread, and sustainability of health and care technologies},
  author={Greenhalgh, Trisha and Wherton, Joseph and Papoutsi, Chrysanthi and Lynch, Jennifer and Hughes, Gemma and Hinder, Susan and Fahy, Nick and Procter, Rob and Shaw, Sara and others},
  journal={Journal of medical Internet research},
  volume={19},
  number={11},
  pages={e8775},
  year={2017},
  publisher={JMIR Publications Inc., Toronto, Canada}
}

@article{levesque2013patient,
  title={Patient-centred access to health care: conceptualising access at the interface of health systems and populations},
  author={Levesque, Jean-Frederic and Harris, Mark F and Russell, Grant},
  journal={International journal for equity in health},
  volume={12},
  number={1},
  pages={18},
  year={2013},
  publisher={Springer}
}

@article{black2013beyond,
  title={Beyond incentives for involvement to compensation for consultants: increasing equity in CBPR approaches},
  author={Black, Kristin Z and Hardy, Christina Yongue and De Marco, Molly and Ammerman, Alice S and Corbie-Smith, Giselle and Council, Barbara and Ellis, Danny and Eng, Eugenia and Harris, Barbara and Jackson, Melvin and others},
  journal={Progress in community health partnerships: research, education, and action},
  volume={7},
  number={3},
  pages={263--270},
  year={2013},
  publisher={Johns Hopkins University Press}
}

@article{shen2021everyday,
  title={Everyday algorithm auditing: Understanding the power of everyday users in surfacing harmful algorithmic behaviors},
  author={Shen, Hong and DeVos, Alicia and Eslami, Motahhare and Holstein, Kenneth},
  journal={Proceedings of the ACM on Human-Computer Interaction},
  volume={5},
  number={CSCW2},
  pages={1--29},
  year={2021},
  publisher={ACM New York, NY, USA}
}

@article{newman2011community,
  title={Community advisory boards in community-based participatory research: a synthesis of best processes},
  author={Newman, Susan D and Andrews, Jeannette O and Magwood, Gayenell S and Jenkins, Carolyn and Cox, Melissa J and Williamson, Deborah C},
  journal={Preventing chronic disease},
  volume={8},
  number={3},
  pages={A70},
  year={2011}
}

@misc{nist2023airmf,
  author       = {{National Institute of Standards and Technology}},
  title        = {{AI RMF Core}},
  year         = {2023},
  howpublished = {AI Resource Center},
  url          = {https://airc.nist.gov/airmf-resources/airmf/5-sec-core/},
  note         = {Accessed: October 2, 2026}
}

@book{costanzachock2020design,
  author    = {Costanza-Chock, Sasha},
  title     = {Design Justice: Community-Led Practices to Build the Worlds We Need},
  year      = {2020},
  publisher = {The MIT Press},
  url       = {https://designjustice.mitpress.mit.edu/}
}

@inproceedings{selbst2019fairness,
author = {Selbst, Andrew and Boyd, Danah and Friedler, Sorelle and Venkatasubramanian, Suresh and Vertesi, Janet},
year = {2019},
month = {01},
pages = {59-68},
title = {Fairness and Abstraction in Sociotechnical Systems},
doi = {10.1145/3287560.3287598}
}

@book{herd2018administrative,
  title     = {Administrative Burden: Policymaking by Other Means},
  author    = {Herd, Pamela and Moynihan, Donald P.},
  year      = {2018},
  publisher = {Russell Sage Foundation},
  address   = {New York},
  doi       = {10.7758/9781610448789}
}

@article{Hargittai_2002, title={Second-Level Digital Divide: Differences in People’s Online Skills}, volume={7}, url={https://firstmonday.org/ojs/index.php/fm/article/view/942}, DOI={10.5210/fm.v7i4.942},  number={4}, journal={First Monday}, author={Hargittai, Eszter}, year={2002}, month={Apr.} }

@book{justice_costanza,
author = {Costanza-Chock, Sasha},
year = {2020},
month = {03},
pages = {},
title = {Design Justice: Community-Led Practices to Build the Worlds We Need},
isbn = {9780262356862},
doi = {10.7551/mitpress/12255.001.0001}
}

@unknown{sloane_Participation,
author = {Sloane, Mona and Moss, Emanuel and Awomolo, Olaitan and Forlano, Laura},
year = {2020},
month = {07},
pages = {},
title = {Participation is not a Design Fix for Machine Learning},
doi = {10.48550/arXiv.2007.02423}
}

@article{israel1998,
author = {Israel, Barbara and Schulz, Amy and Parker, Edith and Becker, Adam},
year = {1998},
month = {02},
pages = {173-202},
title = {REVIEW OF COMMUNITY-BASED RESEARCH: Assessing Partnership Approaches to Improve Public Health},
volume = {19},
journal = {Annual Review of Public Health},
doi = {10.1146/annurev.publhealth.19.1.173}
}

@article{obermeyer2019dissecting,
  title={Dissecting racial bias in an algorithm used to manage the health of populations},
  author={Obermeyer, Ziad and Powers, Brian and Vogeli, Christine and Mullainathan, Sendhil},
  journal={Science},
  volume={366},
  number={6464},
  pages={447--453},
  year={2019},
  publisher={American Association for the Advancement of Science}
}

@article{baillifard2025effective,
  title={Effective learning with a personal AI tutor: A case study},
  author={Baillifard, Ambroise and Gabella, Maxime and Lavenex, Pamela Banta and Martarelli, Corinna S},
  journal={Education and Information Technologies},
  volume={30},
  number={1},
  pages={297--312},
  year={2025},
  publisher={Springer}
}

@article{vinuesa2020role,
  title={The role of artificial intelligence in achieving the Sustainable Development Goals},
  author={Vinuesa, Ricardo and Azizpour, Hossein and Leite, Iolanda and Balaam, Madeline and Dignum, Virginia and Domisch, Sami and Fell{\"a}nder, Anna and Langhans, Simone Daniela and Tegmark, Max and Fuso Nerini, Francesco},
  journal={Nature communications},
  volume={11},
  number={1},
  pages={233},
  year={2020},
  publisher={Nature Publishing Group UK London}
}

@article{broecke2023artificial,
  title={Artificial intelligence and the labour market: Introduction},
  author={Broecke, Stijn},
  journal={OECD Employment Outlook},
  volume={93},
  year={2023}
}

@article{chen2022can,
  title={Can digital skill protect against job displacement risk caused by artificial intelligence? Empirical evidence from 701 detailed occupations},
  author={Chen, Ni and Li, Zhi and Tang, Bo},
  journal={PLoS One},
  volume={17},
  number={11},
  pages={e0277280},
  year={2022},
  publisher={Public Library of Science San Francisco, CA USA}
}

@inproceedings{challoumis2024harnessing,
  title={Harnessing AI For Economic Growth-Strategies For Job Creation In A Tech-Driven World},
  author={Challoumis, Constantinos},
  booktitle={XIX International Scientific Conference. London. Great Britain},
  pages={96--131},
  year={2024}
}

@article{farhan2023impact,
  title={The impact of artificial intelligence on human workers},
  author={Farhan, Akhmad},
  journal={Journal of Communication Education},
  volume={17},
  number={2},
  pages={93--104},
  year={2023}
}

@techreport{wef2025futurejobs,
  author      = {{World Economic Forum}},
  title       = {The Future of Jobs Report 2025},
  institution = {World Economic Forum},
  year        = {2025},
  month       = jan,
  url         = {https://www.weforum.org/publications/the-future-of-jobs-report-2025/}
}

@techreport{autor2024applying,
  title={Applying AI to rebuild middle class jobs},
  author={Autor, David},
  year={2024},
  institution={National Bureau of Economic Research}
}

@article{ccetin20248,
  title={8 From Boom to Bust},
  author={{\c{C}}etin, Mahmut Berkan and G{\"u}nd{\"u}z, Selim},
  journal={Economic Uncertainty in the Post-Pandemic Era: Policy Responses and the Way Forward},
  pages={157},
  year={2024},
  publisher={Taylor \& Francis}
}

@article{pandey2024ai,
  title={AI’s effect on employment displacement and the future of work},
  author={Pandey, A and Kumar, S},
  journal={Knowledgeable Research: A Multidisciplinary Peer-Reviewd Refereed Journal},
  volume={3},
  number={03},
  pages={43--55},
  year={2024}
}

@inproceedings{vertesi2019fairness,
  title={Fairness and Abstraction in Sociotechnical Systems},
  author={Vertesi, Janet and Venkatasubramanian, Suresh and Friedler, Sorelle A and Selbst, Andrew D},
  booktitle={Proceedings of the Conference on Fairness, Accountability, and Transparency},
  year={2019}
}

@inproceedings{suresh2021framework,
  title={A framework for understanding sources of harm throughout the machine learning life cycle},
  author={Suresh, Harini and Guttag, John},
  booktitle={Proceedings of the 1st ACM Conference on Equity and Access in Algorithms, Mechanisms, and Optimization},
  pages={1--9},
  year={2021}
}

@inproceedings{theophilou2023learning,
  title={Learning to prompt in the classroom to understand AI limits: A pilot study},
  author={Theophilou, Emily and Koyut{\"u}rk, Cansu and Yavari, Mona and Bursic, Sathya and Donabauer, Gregor and Telari, Alessia and Testa, Alessia and Boiano, Raffaele and Hernandez-Leo, Davinia and Ruskov, Martin and others},
  booktitle={International conference of the Italian association for artificial intelligence},
  pages={481--496},
  year={2023},
  organization={Springer}
}

@article{wang2024artificial,
  title={Artificial intelligence in education: A systematic literature review},
  author={Wang, Shan and Wang, Fang and Zhu, Zhen and Wang, Jingxuan and Tran, Tam and Du, Zhao},
  journal={Expert systems with applications},
  volume={252},
  pages={124167},
  year={2024},
  publisher={Elsevier}
}

@article{cardona2023artificial,
  title={Artificial intelligence and the future of teaching and learning: Insights and recommendations},
  author={Cardona, Miguel A and Rodr{\'\i}guez, Roberto J and Ishmael, Kristina and others},
  journal={US Department of Education, Office of Educational Technology},
  year={2023}
}

@inproceedings{passi2019problem,
  title={Problem formulation and fairness},
  author={Passi, Samir and Barocas, Solon},
  booktitle={Proceedings of the conference on fairness, accountability, and transparency},
  pages={39--48},
  year={2019}
}

@article{bellamy2019ai,
  title={AI Fairness 360: An extensible toolkit for detecting and mitigating algorithmic bias},
  author={Bellamy, Rachel KE and Dey, Kuntal and Hind, Michael and Hoffman, Samuel C and Houde, Stephanie and Kannan, Kalapriya and Lohia, Pranay and Martino, Jacquelyn and Mehta, Sameep and Mojsilovi{\'c}, Aleksandra and others},
  journal={IBM Journal of Research and Development},
  volume={63},
  number={4/5},
  pages={4--1},
  year={2019},
  publisher={IBM}
}

@inproceedings{raji2019actionable,
  title={Actionable auditing: Investigating the impact of publicly naming biased performance results of commercial ai products},
  author={Raji, Inioluwa Deborah and Buolamwini, Joy},
  booktitle={Proceedings of the 2019 AAAI/ACM Conference on AI, Ethics, and Society},
  pages={429--435},
  year={2019}
}

@techreport{muller2026measuring,
  title={Measuring the impact of data centers in the United States economy: Monetary damage from air pollution and greenhouse gas emissions},
  author={Muller, Nicholas Z},
  year={2026},
  institution={National Bureau of Economic Research}
}

@article{acemoglu2025simple,
  title={The simple macroeconomics of AI},
  author={Acemoglu, Daron},
  journal={Economic Policy},
  volume={40},
  number={121},
  pages={13--58},
  year={2025},
  publisher={Oxford University Press}
}

@book{winters2011oligarchy,
  title={Oligarchy},
  author={Winters, Jeffrey A},
  year={2011},
  publisher={Cambridge University Press}
}

@article{michikyan2025differences,
  title={Differences in and relationship between digital access, use, connectivity, skill, engagement, and motivation: implications for digital inequality in online learning among first-generation and continuing-generation undergraduate students},
  author={Michikyan, Minas and Subrahmanyam, Kaveri and Regan, Pamela and Cano, Miguel {\'A}ngel and Castillo, Linda G and Harkness, Audrey and Schwartz, Seth J},
  journal={Discover education},
  volume={4},
  number={1},
  pages={9},
  year={2025},
  publisher={Springer}
}

@article{bastani2025generative,
  title={Generative AI without guardrails can harm learning: Evidence from high school mathematics},
  author={Bastani, Hamsa and Bastani, Osbert and Sungu, Alp and Ge, Haosen and Kabakc{\i}, {\"O}zge and Mariman, Rei},
  journal={Proceedings of the National Academy of Sciences},
  volume={122},
  number={26},
  pages={e2422633122},
  year={2025},
  publisher={National Academy of Sciences}
}

@article{sezgin2025evaluating,
  title={Evaluating user experiences with an AI chatbot for health-related social needs: A cross-sectional mixed methods study},
  author={Sezgin, Emre and Jackson, Daniel I and Hussain, Syed-Amad and Kocaballi, A Baki and Richardson, Carson and Skeens, Micah and Fosler-Lussier, Eric and Ewing, Aldenise P and Donneyong, Macarius and Pai, Ahna},
  journal={medRxiv},
  pages={2025--06},
  year={2025},
  publisher={Cold Spring Harbor Laboratory Press}
}

@techreport{aiken2025scalable,
  title={Scalable targeting of social protection: when do algorithms out-perform surveys and community knowledge?},
  author={Aiken, Emily and Ashraf, Anik and Blumenstock, Joshua and Guiteras, Raymond and Mobarak, Ahmed Mushfiq},
  year={2025},
  institution={National Bureau of Economic Research}
}

@article{aiken2022machine,
  title={Machine learning and phone data can improve targeting of humanitarian aid},
  author={Aiken, Emily and Bellue, Suzanne and Karlan, Dean and Udry, Chris and Blumenstock, Joshua E},
  journal={Nature},
  volume={603},
  number={7903},
  pages={864--870},
  year={2022},
  publisher={Nature Publishing Group UK, London}
}

@inproceedings{kube2019allocating,
  title={Allocating interventions based on predicted outcomes: A case study on homelessness services},
  author={Kube, Amanda and Das, Sanmay and Fowler, Patrick J},
  booktitle={Proceedings of the AAAI Conference on Artificial Intelligence},
  volume={33},
  number={01},
  pages={622--629},
  year={2019}
}

@article{borah2026whose,
  title={Whose Norms? Disentangling Cultural and Personal Alignment in Large Language Models},
  author={Borah, Angana and Augenstein, Isabelle and Mihalcea, Rada},
  journal={arXiv preprint arXiv:2606.07877},
  year={2026}
}

@article{ghazinoory2025ai,
  title={How AI contributes to poverty alleviation: A systematic literature review},
  author={Ghazinoory, Sepehr and Pahlavanian, Mercedeh and Fatemi, Mehdi and Parvin, Fatemeh and Ahad Bhat, Sayna},
  journal={Wiley Interdisciplinary Reviews: Data Mining and Knowledge Discovery},
  volume={15},
  number={2},
  pages={e70003},
  year={2025},
  publisher={Wiley Online Library}
}

@article{hr2022artificial,
  title={Artificial Intelligence and Poverty Alleviation: A Review},
  author={Hr, Ananya and Majhi, Siddharth and Mukherjee, Arindam and Bala, Pradip Kumar},
  year={2022}
}

@article{favaretto2019big,
  title={Big Data and discrimination: perils, promises and solutions. A systematic review},
  author={Favaretto, Maddalena and De Clercq, Eva and Elger, Bernice Simone},
  journal={Journal of Big Data},
  volume={6},
  number={1},
  pages={1--27},
  year={2019},
  publisher={Springer}
}

@article{lane2023impact,
  title={The impact of AI on the workplace: Main findings from the OECD AI surveys of employers and workers},
  author={Lane, Marguerita and Williams, Morgan and Broecke, Stijn},
  journal={OECD Social, employment and migration working papers},
  year={2023},
  publisher={OECD Publishing}
}

@article{o2024gender,
  title={Gender bias perpetuation and mitigation in AI technologies: challenges and opportunities},
  author={O’Connor, Sinead and Liu, Helen},
  journal={Ai \& Society},
  volume={39},
  number={4},
  pages={2045--2057},
  year={2024},
  publisher={Springer}
}

@inproceedings{borah2025towards,
  title={Towards region-aware bias evaluation metrics},
  author={Borah, Angana and Garimella, Aparna and Mihalcea, Rada},
  booktitle={Proceedings of the 3rd Workshop on Cross-Cultural Considerations in NLP (C3NLP 2025)},
  pages={108--131},
  year={2025}
}

@article{shah2024need,
  title={The need for continuous evaluation of artificial intelligence prediction algorithms},
  author={Shah, Nigam H and Pfeffer, Michael A and Ghassemi, Marzyeh},
  journal={JAMA Network Open},
  volume={7},
  number={9},
  pages={e2433009},
  year={2024}
}

@inproceedings{mitchell2019model,
  title={Model cards for model reporting},
  author={Mitchell, Margaret and Wu, Simone and Zaldivar, Andrew and Barnes, Parker and Vasserman, Lucy and Hutchinson, Ben and Spitzer, Elena and Raji, Inioluwa Deborah and Gebru, Timnit},
  booktitle={Proceedings of the conference on fairness, accountability, and transparency},
  pages={220--229},
  year={2019}
}

@article{hassija2024interpreting,
  title={Interpreting black-box models: a review on explainable artificial intelligence},
  author={Hassija, Vikas and Chamola, Vinay and Mahapatra, Atmesh and Singal, Abhinandan and Goel, Divyansh and Huang, Kaizhu and Scardapane, Simone and Spinelli, Indro and Mahmud, Mufti and Hussain, Amir},
  journal={Cognitive computation},
  volume={16},
  number={1},
  pages={45--74},
  year={2024},
  publisher={Springer}
}

@article{yang2024generalizability,
  title={Generalizability assessment of AI models across hospitals in a low-middle and high income country},
  author={Yang, Jenny and Dung, Nguyen Thanh and Thach, Pham Ngoc and Phong, Nguyen Thanh and Phu, Vu Dinh and Phu, Khiem Dong and Yen, Lam Minh and Thy, Doan Bui Xuan and Soltan, Andrew AS and Thwaites, Louise and others},
  journal={Nature Communications},
  volume={15},
  number={1},
  pages={8270},
  year={2024},
  publisher={Nature Publishing Group UK London}
}

@article{zou2023ai,
  title={AI and housing discrimination: The case of mortgage applications},
  author={Zou, Leying and Khern-am-nuai, Warut},
  journal={AI and Ethics},
  volume={3},
  number={4},
  pages={1271--1281},
  year={2023},
  publisher={Springer}
}

@article{hajian2012methodology,
  title={A methodology for direct and indirect discrimination prevention in data mining},
  author={Hajian, Sara and Domingo-Ferrer, Josep},
  journal={IEEE transactions on knowledge and data engineering},
  volume={25},
  number={7},
  pages={1445--1459},
  year={2012},
  publisher={IEEE}
}

@article{quillian2020racial,
  title={Racial discrimination in the US housing and mortgage lending markets: A quantitative review of trends, 1976--2016},
  author={Quillian, Lincoln and Lee, John J and Honor{\'e}, Brandon},
  journal={Race and Social Problems},
  volume={12},
  number={1},
  pages={13--28},
  year={2020},
  publisher={Springer}
}

@misc{igoe2021algorithmic,
  author       = {Igoe, Katherine J.},
  title        = {Algorithmic Bias in Health Care Exacerbates Social Inequities---How to Prevent It},
  year         = {2021},
  howpublished = {Harvard T.H. Chan School of Public Health},
  url          = {https://www.hsph.harvard.edu/ecpe/how-to-prevent-algorithmic-bias-in-health-care/}
}

@article{kozak2024sociodemographic,
  title={How sociodemographic factors relate to trust in artificial intelligence among students in Poland and the United Kingdom},
  author={Kozak, Jaros{\l}aw and Fel, Stanis{\l}aw},
  journal={Scientific Reports},
  volume={14},
  number={1},
  pages={28776},
  year={2024},
  publisher={Nature Publishing Group UK London}
}

@inproceedings{lee2021included,
  title={Who is included in human perceptions of AI?: Trust and perceived fairness around healthcare AI and cultural mistrust},
  author={Lee, Min Kyung and Rich, Katherine},
  booktitle={Proceedings of the 2021 CHI conference on human factors in computing systems},
  pages={1--14},
  year={2021}
}

@article{post1985assessing,
  title={Assessing the Nestl{\'e} boycott: Corporate accountability and human rights},
  author={Post, James E},
  journal={California Management Review},
  volume={27},
  number={2},
  pages={113--131},
  year={1985},
  publisher={SAGE Publications Sage CA: Los Angeles, CA}
}

@article{tambe2019artificial,
  title={Artificial intelligence in human resources management: Challenges and a path forward},
  author={Tambe, Prasanna and Cappelli, Peter and Yakubovich, Valery},
  journal={California management review},
  volume={61},
  number={4},
  pages={15--42},
  year={2019},
  publisher={SAGE Publications Sage CA: Los Angeles, CA}
}

@article{locke2022preventing,
  title={Preventing bias and inequities in AI-enabled health tools},
  author={Locke, Trevin and Parker, Valerie and Thoumi, A and Goldstein, B and Silcox, C},
  journal={Washington, DC: Duke-Margolis Center for Health Policy},
  year={2022}
}

@article{paulus2020predictably,
  title={Predictably unequal: understanding and addressing concerns that algorithmic clinical prediction may increase health disparities},
  author={Paulus, Jessica K and Kent, David M},
  journal={NPJ digital medicine},
  volume={3},
  number={1},
  pages={99},
  year={2020},
  publisher={Nature Publishing Group UK London}
}

@article{ghasemi2024artificial,
  title={Artificial Intelligence and inequality: Challenges and opportunities},
  author={Ghasemi, G and others},
  year={2024}
}

@inproceedings{winata2025worldcuisines,
  title={Worldcuisines: A massive-scale benchmark for multilingual and multicultural visual question answering on global cuisines},
  author={Winata, Genta Indra and Hudi, Frederikus and Irawan, Patrick Amadeus and Anugraha, David and Putri, Rifki Afina and Yutong, Wang and Nohejl, Adam and Prathama, Ubaidillah Ariq and Ousidhoum, Nedjma and Amriani, Afifa and others},
  booktitle={Proceedings of the 2025 Conference of the Nations of the Americas Chapter of the Association for Computational Linguistics: Human Language Technologies (Volume 1: Long Papers)},
  pages={3242--3264},
  year={2025}
}

@article{parthasarathy2024participatory,
  title={Participatory approaches in AI development and governance: A principled approach},
  author={Parthasarathy, Ambreesh and Phalnikar, Aditya and Jauhar, Ameen and Somayajula, Dhruv and Krishnan, Gokul S and Ravindran, Balaraman},
  journal={arXiv preprint arXiv:2407.13100},
  year={2024}
}

@inproceedings{birhane2022power,
  title={Power to the people? Opportunities and challenges for participatory AI},
  author={Birhane, Abeba and Isaac, William and Prabhakaran, Vinodkumar and Diaz, Mark and Elish, Madeleine Clare and Gabriel, Iason and Mohamed, Shakir},
  booktitle={Proceedings of the 2nd ACM Conference on Equity and Access in Algorithms, Mechanisms, and Optimization},
  pages={1--8},
  year={2022}
}

@inproceedings{delgado2023participatory,
  title={The participatory turn in ai design: Theoretical foundations and the current state of practice},
  author={Delgado, Fernando and Yang, Stephen and Madaio, Michael and Yang, Qian},
  booktitle={Proceedings of the 3rd ACM Conference on Equity and Access in Algorithms, Mechanisms, and Optimization},
  pages={1--23},
  year={2023}
}

@inproceedings{park2021human,
  title={Human-AI interaction in human resource management: Understanding why employees resist algorithmic evaluation at workplaces and how to mitigate burdens},
  author={Park, Hyanghee and Ahn, Daehwan and Hosanagar, Kartik and Lee, Joonhwan},
  booktitle={Proceedings of the 2021 CHI conference on human factors in computing systems},
  pages={1--15},
  year={2021}
}

@article{lecher2019amazon,
  title={How Amazon automatically tracks and fires warehouse workers for ‘productivity’},
  author={Lecher, Colin},
  journal={The Verge},
  volume={25},
  pages={2023},
  year={2019},
  publisher={Apr}
}

@article{schneider2020locked,
  title={Locked out by big data: how big data algorithms and machine learning may undermine housing justice},
  author={Schneider, Valerie},
  journal={Colum. Hum. Rts. L. Rev.},
  volume={52},
  pages={251},
  year={2020},
  publisher={HeinOnline}
}

@book{broussard2018artificial,
  title={Artificial unintelligence: How computers misunderstand the world},
  author={Broussard, Meredith},
  year={2018},
  publisher={mit Press}
}

@inproceedings{nwatu2025uplifting,
  title={Uplifting lower-income data: Strategies for socioeconomic perspective shifts in large multi-modal models},
  author={Nwatu, Joan and Ignat, Oana and Mihalcea, Rada},
  booktitle={Proceedings of the 2025 Conference of the Nations of the Americas Chapter of the Association for Computational Linguistics: Human Language Technologies (Volume 1: Long Papers)},
  pages={2127--2144},
  year={2025}
}

@inproceedings{ahuja2023mega,
  title={Mega: Multilingual evaluation of generative ai},
  author={Ahuja, Kabir and Diddee, Harshita and Hada, Rishav and Ochieng, Millicent and Ramesh, Krithika and Jain, Prachi and Nambi, Akshay and Ganu, Tanuja and Segal, Sameer and Ahmed, Mohamed and others},
  booktitle={Proceedings of the 2023 conference on empirical methods in natural language processing},
  pages={4232--4267},
  year={2023}
}

@article{pava2025mind,
  title={Mind the (Language) Gap: mapping the challenges of LLM development in low-resource language contexts},
  author={Pava, Juan and Meinhardt, Caroline and Zaman, Haifa Badi Uz and Friedman, Toni and Truong, Sang T and Zhang, Daniel and Marivate, Vukosi and Koyejo, Sanmi},
  journal={Stanford Institute for Human-Centered Artificial Intelligence (HAI): Stanford, CA, USA},
  year={2025}
}

@inproceedings{ahia2023all,
  title={Do all languages cost the same? tokenization in the era of commercial language models},
  author={Ahia, Orevaoghene and Kumar, Sachin and Gonen, Hila and Kasai, Jungo and Mortensen, David R and Smith, Noah A and Tsvetkov, Yulia},
  booktitle={Proceedings of the 2023 Conference on empirical methods in natural language processing},
  pages={9904--9923},
  year={2023}
}

@inproceedings{emma2020energy,
  title={Energy and policy considerations for modern deep learning research},
  author={Emma, Strubell and Ananya, Ganesh and Andrew, McCallum},
  booktitle={Proceedings of the AAAI Conference on Artificial Intelligence},
  volume={34},
  number={09},
  pages={13693--13696},
  year={2020}
}

@article{cottier2024rising,
  title={The rising costs of training frontier AI models},
  author={Cottier, Ben and Rahman, Robi and Fattorini, Loredana and Maslej, Nestor and Besiroglu, Tamay and Owen, David},
  journal={arXiv preprint arXiv:2405.21015},
  year={2024}
}

@article{trotsyuk2023stronger,
  title={Stronger regulation of AI in biomedicine},
  author={Trotsyuk, Artem A and Federico, Carole A and Cho, Mildred K and Altman, Russ B and Magnus, David},
  journal={Science translational medicine},
  volume={15},
  number={713},
  pages={eadi0336},
  year={2023},
  publisher={American Association for the Advancement of Science}
}

@inproceedings{zou2025digital,
  title={Digital learning in the 21st century: trends, challenges, and innovations in technology integration},
  author={Zou, Yumei and Kuek, Florence and Feng, Wenqin and Cheng, Xiaoli},
  booktitle={Frontiers in Education},
  volume={10},
  pages={1562391},
  year={2025},
  organization={Frontiers Media SA}
}

@article{ma2025racial,
  author  = {Ma, Xingchuan and Gao, Rong},
  title   = {Racial and Gender Bias in {AI} Training Data},
  journal = {Journal of Ethics in Scientific and Technological Innovations},
  volume  = {3},
  year    = {2025},
  pages   = {114--122},
  url     = {https://bpb-us-e1.wpmucdn.com/you.stonybrook.edu/dist/d/5771/files/2025/02/Racial-and-Gender-Bias-in-AI-Training-Data.pdf}
}

@article{talati2021artificial,
  title={Artificial Intelligence and unintended bias: A call for responsible innovation},
  author={Talati, Dhruvitkumar},
  journal={International Journal of Science and Research Archive},
  volume={2},
  number={2},
  pages={298--312},
  year={2021}
}

@article{widder2023open,
  title={Open (for business): Big tech, concentrated power, and the political economy of open AI},
  author={Widder, David Gray and West, Sarah and Whittaker, Meredith},
  journal={appear in Nature},
  year={2023}
}

@article{laforge2024bridging,
  title={Bridging the AI governance divide},
  author={LaForge, G and Muggah, R and Seiler, G},
  journal={New America and the Igarap{\'e}},
  year={2024}
}

@inproceedings{mihalcea2025ai,
  title={Why AI is WEIRD and shouldn't be this way: towards AI for everyone, with everyone, by everyone},
  author={Mihalcea, Rada and Ignat, Oana and Bai, Longju and Borah, Angana and Chiruzzo, Luis and Jin, Zhijing and Kwizera, Claude and Nwatu, Joan and Poria, Soujanya and Solorio, Thamar},
  booktitle={Proceedings of the AAAI conference on artificial intelligence},
  volume={39},
  number={27},
  pages={28657--28670},
  year={2025}
}

@article{alsaleh2024impact,
  title={The impact of technological advancement on culture and society},
  author={Alsaleh, Abdullah},
  journal={Scientific Reports},
  volume={14},
  number={1},
  pages={32140},
  year={2024},
  publisher={Nature Publishing Group UK London}
}

@article{jakobsen2023literature,
  title={A literature review of smart technology domains with implications for research on smart rural communities},
  author={Jakobsen, Kine and Mikalsen, Marius and Lilleng, Grethe},
  journal={Technology in Society},
  volume={75},
  pages={102397},
  year={2023},
  publisher={Elsevier}
}

@misc{dizikes2022automation,
  author       = {Dizikes, Peter},
  title        = {Study: Automation Drives Income Inequality},
  year         = {2022},
  month        = nov,
  howpublished = {MIT News},
  url          = {https://news.mit.edu/2022/automation-drives-income-inequality-1121},
  note         = {Published November 21, 2022}
}

@article{xiao2024bridging,
  title={Bridging the digital divide: the impact of technological innovation on income inequality and human interactions},
  author={Xiao, Anran and Xu, Zeshui and Skare, Marinko and Qin, Yong and Wang, Xinxin},
  journal={Humanities and Social Sciences Communications},
  volume={11},
  number={1},
  pages={809},
  year={2024},
  publisher={Palgrave}
}

@book{warschauer2003technology,
  title={Technology and social inclusion},
  author={Warschauer, Mark},
  volume={89},
  year={2003},
  publisher={Cambridge, ma: mit Press}
}

@article{birhane2019algorithmic,
  title={Algorithmic injustices: Towards a relational ethics},
  author={Birhane, Abeba and Cummins, Fred},
  journal={arXiv preprint arXiv:1912.07376},
  year={2019}
}

@article{pennycook2019fighting,
  title={Fighting misinformation on social media using crowdsourced judgments of news source quality},
  author={Pennycook, Gordon and Rand, David G},
  journal={Proceedings of the national academy of sciences},
  volume={116},
  number={7},
  pages={2521--2526},
  year={2019},
  publisher={National Academy of Sciences}
}

@misc{eubanksautomating,
  title={Automating Inequality: How High-Tech Tools Profile, Police, and Punish the Poor},
  author={Eubanks, Virginia},
  publisher={HeinOnline}
}

@inproceedings{moavenzadeh2018designing,
  title={Designing a Seamless Integrated Mobility System (SIMSystem)--A Manifesto for Transforming Passenger and Goods Mobility},
  author={Moavenzadeh, John and Padilla-Taylor, Victor},
  year={2018},
  organization={tech. rep., World Economic Forum}
}

@article{dimaggio2001second,
  title={Second-Level Digital Divide Differences in People's online skills},
  author={DiMaggio, P and Hargittai, E},
  year={2001}
}

@article{lowe2016conceptual,
  title={The conceptual mismatch: A qualitative analysis of transportation costs and stressors for low-income adults},
  author={Lowe, Kate and Mosby, Kim},
  journal={Transport Policy},
  volume={49},
  pages={1--8},
  year={2016},
  publisher={Elsevier}
}

@article{modicamore2022economic,
  title={Economic impacts of removing transportation barriers to employment for individuals with disabilities through autonomous vehicle adoption},
  author={Modicamore, Dominic and Voigt, George and Clark, Danny and Murphy, Jack and Layman, Elizabeth},
  journal={National Disability Institute},
  year={2022}
}

@article{kapsalis2024disabled,
  title={Disabled-by-design: effects of inaccessible urban public spaces on users of mobility assistive devices--a systematic review},
  author={Kapsalis, Efthimis and Jaeger, Nils and Hale, Jonathan},
  journal={Disability and Rehabilitation: Assistive Technology},
  volume={19},
  number={3},
  pages={604--622},
  year={2024},
  publisher={Taylor \& Francis}
}

@article{maleki2024role,
  title={The role of AI in hospitals and clinics: transforming healthcare in the 21st century},
  author={Maleki Varnosfaderani, Shiva and Forouzanfar, Mohamad},
  journal={Bioengineering},
  volume={11},
  number={4},
  pages={337},
  year={2024},
  publisher={MDPI}
}

@article{robinson2015digital,
  title={Digital inequalities and why they matter},
  author={Robinson, Laura and Cotten, Shelia R and Ono, Hiroshi and Quan-Haase, Anabel and Mesch, Gustavo and Chen, Wenhong and Schulz, Jeremy and Hale, Timothy M and Stern, Michael J},
  journal={Information, communication \& society},
  volume={18},
  number={5},
  pages={569--582},
  year={2015},
  publisher={Taylor \& Francis}
}

@article{van2006digital,
  title={Digital divide research, achievements and shortcomings},
  author={Van Dijk, Jan AGM},
  journal={Poetics},
  volume={34},
  number={4-5},
  pages={221--235},
  year={2006},
  publisher={Elsevier}
}

@article{zastrow2019china,
  title={China's tree-planting drive could falter in a warming world},
  author={Zastrow, Mark},
  journal={Nature},
  volume={573},
  number={7775},
  pages={474--476},
  year={2019},
  publisher={Nature Publishing Group}
}

@book{costanza2020design,
  title={Design justice: Community-led practices to build the worlds we need},
  author={Costanza-Chock, Sasha},
  year={2020},
  publisher={The MIT Press}
}

@article{iyengar2019origins,
  title={The origins and consequences of affective polarization in the United States},
  author={Iyengar, Shanto and Lelkes, Yphtach and Levendusky, Matthew and Malhotra, Neil and Westwood, Sean J},
  journal={Annual review of political science},
  volume={22},
  number={1},
  pages={129--146},
  year={2019},
  publisher={Annual Reviews}
}

@article{douglas2017psychology,
  title={The psychology of conspiracy theories},
  author={Douglas, Karen M and Sutton, Robbie M and Cichocka, Aleksandra},
  journal={Current directions in psychological science},
  volume={26},
  number={6},
  pages={538--542},
  year={2017},
  publisher={Sage Publications Sage CA: Los Angeles, CA}
}

@misc{doyle2017weapons,
  title={Weapons of Math Destruction: How Big Data Increases Inequality and Threatens Democracy: , by Cathy O'Neil. New York, NY: Crown Publishers, 2016. 272 pp. \$26.00 hardcover. ISBN 9780553418811 (hardcover).},
  author={Doyle, Tony},
  year={2017},
  publisher={Taylor \& Francis}
}

@article{kaltwasser2022ai,
  title={AI Brings new opportunities for patient financial navigation},
  author={Kaltwasser, J},
  journal={MHE Publication},
  year={2022}
}

@article{cross2024bias,
  title={Bias in medical AI: implications for clinical decision-making},
  author={Cross, James L and Choma, Michael A and Onofrey, John A},
  journal={PLOS digital health},
  volume={3},
  number={11},
  pages={e0000651},
  year={2024},
  publisher={Public Library of Science San Francisco, CA USA}
}

@article{kuziemsky2019role,
  title={Role of artificial intelligence within the telehealth domain},
  author={Kuziemsky, Craig and Maeder, Anthony J and John, Oommen and Gogia, Shashi B and Basu, Arindam and Meher, Sushil and Ito, Marcia},
  journal={Yearbook of medical informatics},
  volume={28},
  number={01},
  pages={035--040},
  year={2019},
  publisher={Georg Thieme Verlag KG}
}

@article{craig2021leveraging,
  title={Leveraging data and digital health technologies to assess and impact social determinants of health (SDoH): a state-of-the-art literature review},
  author={Craig, Kelly J Thomas and Fusco, Nicole and Gunnarsdottir, Thrudur and Chamberland, Luc and Snowdon, Jane L and Kassler, William J},
  journal={Online Journal of Public Health Informatics},
  volume={13},
  number={3},
  pages={E14},
  year={2021}
}

@article{kreienbrinck2025usability,
  title={Usability of technological tools to overcome language barriers in healthcare--a scoping review},
  author={Kreienbrinck, Annika and Hanft-Robert, Saskia and Forray, Alina Ioana and Nozewu, Asithandile and M{\"o}sko, Mike},
  journal={Archives of Public Health},
  volume={83},
  number={1},
  pages={52},
  year={2025},
  publisher={Springer}
}

@article{rasouli2024role,
  title={The role of artificial intelligence in modern medical education and practice: A systematic literature review},
  author={Rasouli, Shiva and Alkurdi, Duha and Jia, Bochen},
  journal={medrxiv},
  pages={2024--07},
  year={2024},
  publisher={Cold Spring Harbor Laboratory Press}
}

@article{michaeli2024healthcare,
  title={The healthcare workforce shortage of nurses and physicians: practice, theory, evidence, and ways forward},
  author={Michaeli, Daniel Tobias and Michaeli, Julia Caroline and Albers, Sebastian and Michaeli, Thomas},
  journal={Policy, Politics, \& Nursing Practice},
  volume={25},
  number={4},
  pages={216--227},
  year={2024},
  publisher={Sage Publications Sage CA: Los Angeles, CA}
}

@article{weinhold2014understanding,
  title={Understanding shortages of sufficient health care in rural areas},
  author={Weinhold, Ines and Gurtner, Sebastian},
  journal={Health policy},
  volume={118},
  number={2},
  pages={201--214},
  year={2014},
  publisher={Elsevier}
}

@article{naylor2019geographic,
  title={Geographic variation in spatial accessibility of US healthcare providers},
  author={Naylor, Keith B and Tootoo, Joshua and Yakusheva, Olga and Shipman, Scott A and Bynum, Julie PW and Davis, Matthew A},
  journal={Plos one},
  volume={14},
  number={4},
  pages={e0215016},
  year={2019},
  publisher={Public Library of Science San Francisco, CA USA}
}

@article{shanmugam2025generative,
  title={Generative artificial intelligence in medicine},
  author={Shanmugam, Divya and Agrawal, Monica and Movva, Rajiv and Chen, Irene Y and Ghassemi, Marzyeh and Jacobs, Maia and Pierson, Emma},
  journal={Annual Review of Biomedical Data Science},
  volume={8},
  number={1},
  pages={199--226},
  year={2025},
  publisher={Annual Reviews}
}

@article{stacy2020access,
  title={Access to opportunity through equitable transportation},
  author={Stacy, Christina and Su, Yipeng and Noble, Eleanor and Stern, Alena and Blagg, Kristin and Rainer, Macy and Ezike, Richard},
  journal={Washington DC},
  year={2020}
}

@misc{stamps2025ubuntu,
  author       = {{Penny W. Stamps School of Art \& Design}},
  title        = {{Ubuntu-AI}: New Collaborations from African Heritage Communities at the Intersections of Art, Design, and Artificial Intelligence},
  year         = {2025},
  month        = jan,
  day          = {27},
  howpublished = {University of Michigan},
  url          = {https://stamps.umich.edu/news/ubuntu-ai}
}

@book{ritchie2023practicing,
  title={Practicing new worlds: Abolition and emergent strategies},
  author={Ritchie, Andrea},
  year={2023},
  publisher={AK Press}
}

@article{sanchez2003moving,
  title={Moving to equity: Addressing inequitable effects of transportation policies on minorities},
  author={Sanchez, Thomas W and Stolz, Rich and Ma, Jacinta S},
  year={2003}
}

@article{lee2019machine,
  title={The machine learning-based dropout early warning system for improving the performance of dropout prediction},
  author={Lee, Sunbok and Chung, Jae Young},
  journal={Applied Sciences},
  volume={9},
  number={15},
  pages={3093},
  year={2019},
  publisher={MDPI}
}

@article{kulik2016effectiveness,
  title={Effectiveness of intelligent tutoring systems: A meta-analytic review},
  author={Kulik, James A and Fletcher, John D},
  journal={Review of educational research},
  volume={86},
  number={1},
  pages={42--78},
  year={2016},
  publisher={Sage Publications Sage CA: Los Angeles, CA}
}

@misc{ncesSEP2017archive,
  author       = {{National Center for Education Statistics}},
  title        = {State Education Practices (SEP): Table Archive},
  howpublished = {U.S. Department of Education},
  url          = {https://nces.ed.gov/programs/statereform/archive.asp},
  note         = {Includes archived tables with data for 2017 and 2017--18; accessed September 29, 2026}
}

@article{jiang2016basic,
  title={Basic facts about low-income children: Children under 18 years},
  author={Jiang, Yang and Ekono, Mercedes and Skinner, Curtis},
  journal={National Center for Children in Poverty, Mailman School of Public Health, Columbia University},
  year={2016}
}

@book{luckin2018machine,
  title={Machine Learning and Human Intelligence. The future of education for the 21st century},
  author={Luckin, Rosemary},
  year={2018},
  publisher={UCL institute of education press}
}

@book{gemreport2015education,
  author    = {{Global Education Monitoring Report Team}},
  title     = {Education for All 2000--2015: Achievements and Challenges},
  series    = {EFA Global Monitoring Report},
  year      = {2015},
  publisher = {UNESCO Publishing},
  address   = {Paris},
  url       = {https://unesdoc.unesco.org/ark:/48223/pf0000232205}
}

@article{robinson2025computing,
  title={Computing for community-based economies: A sociotechnical ecosystem for democratic, egalitarian, and sustainable futures},
  author={Robinson, Kwame Porter and Eglash, Ron and Robert, Lionel and Bennett, Audrey and Guzdial, Mark and Nayebare, Michael},
  journal={The Information Society},
  volume={41},
  number={5},
  pages={290--314},
  year={2025},
  publisher={Taylor \& Francis}
}

@incollection{garvin2023counter,
  title={Counter-hegemonic AI: The role of artisanal identity in the design of automation for a liberated economy},
  author={Garvin, Matthew and Eglash, Ron and Robinson, Kwame Porter and Robert, Lionel and Guzdial, Mark and Bennett, Audrey},
  booktitle={AI and the future of creative work},
  pages={71--88},
  year={2023},
  publisher={Routledge}
}

@inproceedings{suresh2024participation,
  title={Participation in the age of foundation models},
  author={Suresh, Harini and Tseng, Emily and Young, Meg and Gray, Mary and Pierson, Emma and Levy, Karen},
  booktitle={Proceedings of the 2024 ACM Conference on Fairness, Accountability, and Transparency},
  pages={1609--1621},
  year={2024}
}

@phdthesis{robinson2024computing,
  title={Computing for community-based economies},
  school={University of Michigan}, 
  author={Robinson, Kwame},
  year={2024}
}

@incollection{rathore2024role,
  title={The role of artificial intelligence in social welfare: Harnessing AI for positive societal impact},
  author={Rathore, Manas},
  booktitle={AI in the social and business world: A comprehensive approach},
  pages={277--293},
  year={2024},
  publisher={Bentham Science Publishers}
}

@book{edin20152,
  title={\$2.00 a day: Living on almost nothing in America},
  author={Edin, Kathryn and Shaefer, H Luke},
  year={2015},
  publisher={Houghton Mifflin Harcourt}
}

@misc{gillespie2025bankrate,
  title={Bankrate’s 2025 annual emergency savings report. Bankrate},
  author={Gillespie, L},
  year={2025}
}

@article{korinek2025concentrating,
  title={Concentrating intelligence: Scaling and market structure in artificial intelligence},
  author={Korinek, Anton and Vipra, Jai},
  journal={Economic Policy},
  volume={40},
  number={121},
  pages={225--256},
  year={2025}
}

@article{romero2024cvqa, title={CVQA: Culturally-diverse Multilingual Visual Question Answering Benchmark}, author={Romero, David and Lyu, Chenyang and Wibowo, Haryo Akbarianto and Lynn, Teresa and Hamed, Injy and Kishore, Aditya Nanda and Mandal, Aishik and Dragonetti, Alina and Abzaliev, Artem and Tonja, Atnafu Lambebo and others}, journal={arXiv preprint arXiv:2406.05967}, year={2024} }

@inproceedings{nwatu2023bridging,
  title={Bridging the Digital Divide: Performance Variation across Socio-Economic Factors in Vision-Language Models},
  author={Nwatu, Joan and Ignat, Oana and Mihalcea, Rada},
  booktitle={Proceedings of the 2023 Conference on Empirical Methods in Natural Language Processing},
  pages={10686--10702},
  year={2023}
}

@article{henrich2010weirdest,
  title={The weirdest people in the world?},
  author={Henrich, Joseph and Heine, Steven J and Norenzayan, Ara},
  journal={Behavioral and brain sciences},
  volume={33},
  number={2-3},
  pages={61--83},
  year={2010},
  publisher={Cambridge University Press}
}

@inproceedings{nekoto2020participatory,
    title = "Participatory Research for Low-resourced Machine Translation: A Case Study in {A}frican Languages",
    author = {Nekoto, Wilhelmina  and
      Marivate, Vukosi  and
      Matsila, Tshinondiwa  and
      Fasubaa, Timi  and
      Fagbohungbe, Taiwo  and
      Akinola, Solomon Oluwole  and
      Muhammad, Shamsuddeen  and
      Kabongo Kabenamualu, Salomon  and
      Osei, Salomey  and
      Sackey, Freshia  and
      Niyongabo, Rubungo Andre  and
      Macharm, Ricky  and
      Ogayo, Perez  and
      Ahia, Orevaoghene  and
      Berhe, Musie Meressa  and
      Adeyemi, Mofetoluwa  and
      Mokgesi-Selinga, Masabata  and
      Okegbemi, Lawrence  and
      Martinus, Laura  and
      Tajudeen, Kolawole  and
      Degila, Kevin  and
      Ogueji, Kelechi  and
      Siminyu, Kathleen  and
      Kreutzer, Julia  and
      Webster, Jason  and
      Ali, Jamiil Toure  and
      Abbott, Jade  and
      Orife, Iroro  and
      Ezeani, Ignatius  and
      Dangana, Idris Abdulkadir  and
      Kamper, Herman  and
      Elsahar, Hady  and
      Duru, Goodness  and
      Kioko, Ghollah  and
      Espoir, Murhabazi  and
      van Biljon, Elan  and
      Whitenack, Daniel  and
      Onyefuluchi, Christopher  and
      Emezue, Chris Chinenye  and
      Dossou, Bonaventure F. P.  and
      Sibanda, Blessing  and
      Bassey, Blessing  and
      Olabiyi, Ayodele  and
      Ramkilowan, Arshath  and
      {\"O}ktem, Alp  and
      Akinfaderin, Adewale  and
      Bashir, Abdallah},
    editor = "Cohn, Trevor  and
      He, Yulan  and
      Liu, Yang",
    booktitle = "Findings of the Association for Computational Linguistics: EMNLP 2020",
    month = nov,
    year = "2020",
    address = "Online",
    publisher = "Association for Computational Linguistics",
    url = "https://aclanthology.org/2020.findings-emnlp.195",
    doi = "10.18653/v1/2020.findings-emnlp.195",
    pages = "2144--2160",
}
\end{document}